\documentclass[10pt,journal,final]{IEEEtran}
\usepackage{amsmath,amsfonts}

\usepackage{amssymb}
\usepackage{amsthm}
\usepackage{algorithm}
\usepackage{algpseudocode}

\usepackage{xcolor}
\usepackage{array}
\usepackage{flushend}

\renewcommand{\qed}{\hfill \textcolor{black}{$\blacksquare$}}
\usepackage{textcomp}

\usepackage{colortbl}   % 用于单元格背景上色
\usepackage{xcolor}     % 用于定义颜色

\usepackage{stfloats}
\usepackage{url}
\usepackage{verbatim}
\usepackage{graphicx}
\usepackage{cite}
\usepackage{setspace}%使用间距宏包
\usepackage{booktabs}
\usepackage{multirow}
\usepackage{cuted}%%\stripsep-3pt
\usepackage{makecell}     % \makecell 支持单元格内换行
\usepackage{tabularx}
\usepackage{algpseudocode}

\newcolumntype{C}[1]{>{\centering\arraybackslash}m{#1}} % 居中+垂直居中列

\begin{document}

\title{Multifunctional Secure Electromagnetic Processing in Dynamic Scattering Array Systems}

\author{Jingyi Wang, Davide Dardari, \IEEEmembership{Fellow,~IEEE}, and Fanggang Wang, \IEEEmembership{Senior Member,~IEEE}

\thanks{Jingyi Wang and Fanggang Wang are with the State Key Laboratory of Advanced Rail Autonomous Operation, Frontiers Science Center for Smart High-Speed Railway System, School of Electronics and Information Engineering, Beijing Jiaotong University, Beijing 100044, China (e-mail: wangjyyy@bjtu.edu.cn; wangfg@bjtu.edu.cn).
}

\thanks{Davide Dardari is with WiLAB, Department of Electrical and Information
Engineering ``Guglielmo Marconi," CNIT, University of Bologna, 40126
Bologna, Italy (e-mail: davide.dardari@unibo.it).
}
}
\maketitle

\begin{abstract}
As wireless systems evolve toward large-scale antenna apertures, achieving physical-layer security (PLS) with low radio-frequency (RF) hardware complexity has become increasingly critical. This paper investigates PLS in dynamic scattering array (DSA) systems, where a few active elements interact with reconfigurable passive scatterers through strong mutual coupling for direct electromagnetic (EM)-domain processing. We develop a multifunctional secure transmission framework that jointly designs digital excitations and shared DSA loads to synthesize a confidential mode and multiple artificial-noise (AN) modes under two eavesdropper channel state information (CSI) assumptions. For location-dependent CSI over a potential eavesdropping region, we formulate a security-oriented EM synthesis problem to strengthen the legitimate response with minimal AN interference, while suppressing confidential-signal leakage and generating spatial jamming across the region. We further establish bounds relating the EM synthesis errors to conventional signal-to-interference-plus-noise ratio and secrecy-rate metrics, and solve the joint design via alternating optimization. For statistical CSI, we minimize the secrecy outage probability using a sample-based shared-load current-space optimization algorithm. Numerical results demonstrate that the proposed designs outperform representative beamforming and metasurface-based benchmarks under the same RF-chain budget, while offering competitive performance with substantially fewer RF chains than an aperture-matched fully digital array.

\end{abstract}


\section{Introduction}
The broadcast nature of wireless propagation makes confidential transmission inherently vulnerable to eavesdropping.
Physical-layer security (PLS) provides a complementary approach to conventional cryptographic techniques by exploiting the characteristics of wireless channels to protect information at the signal level \cite{Mukherjee2014PLSSurvey,PasDar:J15}. 

Conventional PLS is rooted in Wyner's wiretap-channel framework, which established the possibility of information-theoretically secure communication by exploiting the channel advantage of legitimate receivers over eavesdroppers \cite{wyner1975wire}. In multi-antenna systems, the available spatial degrees of freedom (DoF) have subsequently been exploited through transmit beamforming and artificial noise (AN). 
In particular, secrecy-capacity analyses have shown that directional beamforming can be optimal for canonical multi-antenna wiretap channels \cite{khisti2010secure}, while AN can deliberately degrade the eavesdropping channel with limited interference to the intended receiver \cite{goel2008guaranteeing}. Building on these principles, extensive studies have investigated secrecy-rate maximization, joint confidential-signal and AN design, power allocation, and robust beamforming under imperfect eavesdropper channel state information (CSI) \cite{li2011optimal}. More recently, the same precoding-based security paradigm has been extended to hybrid millimeter-wave (mmWave) MIMO transceivers \cite{mao2025joint} and extremely large near-field arrays \cite{zhang2025performance}, where joint beamforming and AN design exploit increasingly rich spatial DoF for secrecy enhancement. Nevertheless, these security functionalities are still realized predominantly in the digital or hybrid precoding domain. Fully digital implementations require an RF chain for each active antenna, whereas hybrid architectures reduce the RF-chain count at the cost of constrained analog processing and coupled digital--analog optimization \cite{Dar:J26,mao2025joint}. 
As antenna apertures scale toward massive and holographic MIMO, the resulting hardware 
complexity, power consumption, and signal-processing overhead become increasingly challenging, motivating the migration of part of the security processing from the digital domain to the electromagnetic (EM) domain \cite{DarTorPasDec:J26}.

Reconfigurable EM structures have recently opened a new avenue for PLS by introducing programmable DoF directly into the wireless propagation and radiation processes. Early studies mainly focused on reconfigurable intelligent surfaces (RISs), where the reflection coefficients of a passive surface are jointly optimized with the active transmit precoder to strengthen the legitimate channel while suppressing the signal observed by eavesdroppers \cite{cui2019secure,tang2021novel,arzykulov2023artificial,zhang2025physical}. This propagation-domain security paradigm has subsequently been extended to more general reconfigurable-surface architectures and more practical eavesdropping models, including double-RIS systems and STAR-RIS-assisted networks with uncertain eavesdropper locations or imperfect CSI \cite{chen2025double,xiao2025robust}. Although such schemes provide additional spatial DoF for secrecy enhancement, the RIS primarily acts as an auxiliary propagation-control device, while the generation and precoding of the confidential and jamming signals are still largely performed by the active transmitter.
More recently, programmable EM structures have begun to move security processing from propagation-domain reconfiguration toward direct wave-domain signal processing. Stacked intelligent metasurfaces (SIMs), for example, employ multiple cascaded programmable layers to manipulate the incident wave as it propagates through the metasurface stack. Such structures have been exploited to jointly realize modulation, beamforming, and AN generation in the wave domain, even for a transmitter with a small number of RF chains\cite{niu2024efficient,niu2024enhancing,ma2026sim}. Dynamic metasurface antennas (DMAs) further integrate reconfigurable subwavelength elements into the radiating aperture itself \cite{zhang20236g,wan2023physical,shlezinger2021dynamic}, and have recently been investigated for secure near-field multiuser transmission through the joint optimization of digital precoding and EM-domain DMA weights\cite{sheng2025near}. These developments demonstrate that programmable EM hardware can not only reshape the propagation channel but also directly participate in the synthesis of security-oriented radiation patterns.
Going beyond spatial power redistribution, information metasurfaces and space--time metasurface antennas have recently enabled security functions to be embedded directly into the EM radiation process. A chaotic information metasurface was experimentally demonstrated to introduce dynamically varying spatiotemporal coding into the radiated field, such that the intended receiver can directly recover the information while unintended receivers observe highly distorted signals \cite{xu2025chaotic}. More recently, a space--time metasurface antenna was proposed to embed information over multiple EM dimensions, including frequency, phase, and programmable delay, thereby enlarging the effective EM state space and providing intrinsic robustness against both eavesdropping and jamming\cite{fang2026space}. 
Collectively, these studies indicate an emerging transition from conventional digital-domain PLS and passive propagation control toward the direct synthesis of security functionalities in the EM domain. 
Nevertheless, existing approaches are generally tied to architecture-specific wave transformations, such as cascaded metasurface layers or constrained metasurface-antenna responses, which motivates the investigation of more general reconfigurable EM processing architectures capable of simultaneously synthesizing multiple security-oriented radiation modes.

In this context, the dynamic scattering array (DSA) proposed in \cite{Dar:J26} provides a general framework for security-oriented EM processing. A DSA consists of a few RF-fed active elements and many reconfigurable passive scatterers interacting through strong mutual coupling in the reactive near field. Jointly controlling the passive loads and RF-chain excitations shapes the current distribution over the entire structure, enabling simultaneous signal processing and radiation in the EM domain. Compared with more constrained wave-domain architectures such as SIMs, a DSA permits more general spatial arrangements and mutual couplings among the scattering elements, while all elements can jointly participate in the radiation process.
This provides a richer set of accessible EM radiation modes within a compact structure and reduces the dependence on a large number of active RF chains. SIMs and similar technologies can be viewed as particular cases of DSAs under specific coupling and radiation constraints. For a fixed scatterer configuration, different RF-chain inputs can excite distinct coupled current distributions and hence different EM radiation modes. From a PLS perspective, this multi-input EM-processing capability provides a natural mechanism for mapping the information-bearing and jamming signals into distinct security-oriented modes, so that confidential transmission and artificial interference can be synthesized jointly at the radiation level rather than solely through digital precoding. Nevertheless, existing studies on DSAs have primarily focused on general-purpose EM processing tasks such as beamforming and MIMO precoding, whereas their potential for physical-layer secure transmission, particularly under limited knowledge of a passive eavesdropper, remains largely unexplored.

Motivated by these observations, we investigate DSA-enabled physical-layer secure transmission through joint digital excitation and reconfigurable EM-domain processing. Specifically, the confidential-information stream and multiple AN streams are simultaneously injected through the active RF ports, while a common configuration of passive loads is optimized to transform these inputs into distinct coupled EM radiation modes. The confidential mode is designed to provide a strong desired response at the legitimate receiver while suppressing information leakage, whereas the AN modes are shaped to produce limited interference at the legitimate receiver and strong spatial jamming toward potential eavesdroppers. Given the difficulty of acquiring a passive eavesdropper's instantaneous CSI, we consider two knowledge regimes: i) the exact location of the eavesdropper is unknown, while location-dependent channel responses over a prescribed potential eavesdropping region are available; ii) only the statistical distribution of the eavesdropper's channel is known. Accordingly, we develop dedicated joint digital/EM transmission designs for regional secure EM synthesis and statistical secrecy-outage optimization, respectively.

The main contributions of this work are summarized as follows:

\begin{itemize}
\item
We establish a multifunctional secure EM transmission framework for DSA-enabled wireless systems, where confidential and AN streams are jointly mapped into distinct radiation modes through the coupled optimization of digital excitations and shared reconfigurable loads. The proposed framework exploits the mutual coupling of active and passive elements to provide additional EM-domain DoF for PLS beyond conventional digital or hybrid precoding.

\item
For location-dependent CSI over a potential eavesdropping region, we formulate a security-oriented EM synthesis problem that jointly shapes the confidential and jamming responses. We further relate the EM-domain synthesis errors to conventional PLS metrics through bounds on the legitimate and eavesdropping signal-to-interference-plus-noise ratios (SINRs) and the secrecy rate, and develop an alternating-optimization algorithm for the joint digital/EM design.

\item
For the case where only statistical CSI of Eve is available, we formulate secrecy-outage-probability (SOP) minimization and develop a shared-load current-space optimization (SLCO) framework. A current-space reformulation and sample-based smooth approximation are employed to enable efficient joint optimization of the confidential mode, AN modes, and DSA loads.

\item
Numerical results demonstrate that the proposed DSA-enabled designs achieve strong secrecy performance with a small number of RF chains. Under the same RF-chain budget, the proposed schemes outperform representative digital/hybrid beamforming and SIM-based benchmarks in terms of regional secrecy rate and secrecy outage, highlighting the security gains provided by the reconfigurable EM-domain DoF.

\end{itemize}

The remainder of this paper is organized as follows.
Section~II introduces the DSA model, and Section~III presents the DSA-enabled secure communication framework.
Sections~IV and~V develop secure transmission designs for location-dependent and statistical Eve CSI, respectively.
Section~VI presents the numerical results, and Section~VII concludes the paper.

\textit{Notation:} 
Variables, vectors, and matrices are written as italic letters $x$, bold italic letters $\boldsymbol{x}$, and bold capital italic letters $\boldsymbol{X}$, respectively. 
${{\mathbb{C}}^{M \times N}}$ denotes the set of all the ${M \times N}$ matrices with complex-valued entries.
$\Re \{  \cdot \} $ represents the real part of the element.
The operators $\mathrm{tr}(\cdot)$,  ${\left(  \cdot  \right)^\mathsf{T}}$, $(\cdot)^*$, and $(\cdot)^\mathsf{H}$ denote the trace of a square matrix, transpose, complex conjugate, and Hermitian transpose, respectively.
The imaginary unit of a complex number is denoted by $\jmath = \sqrt {-1} $.

\section{Dynamic Scattering Array (DSA) Modeling}

A DSA is composed of $N_{\mathrm A}$ active antenna elements connected to $N_{\mathrm A}$ RF chains and $N_{\mathrm S}$ reconfigurable passive scatterers, with $N=N_{\mathrm A}+N_{\mathrm S}$ \cite{Dar:J26}.
The passive scatterers are terminated by tunable loads collected in
\begin{equation}
\label{DefineZ_S}
    \boldsymbol Z_{\mathrm S}(\boldsymbol{\theta})
    =
    \operatorname{diag}
    \big(
    z(\theta_1),\ldots,z(\theta_{N_{\mathrm S}})
    \big)
    \in\mathbb C^{N_{\mathrm S}\times N_{\mathrm S}}
\end{equation}
where
    $\boldsymbol\theta
    =
    [\theta_1,\theta_2,\ldots,\theta_{N_{\mathrm S}}]^{\mathsf T}$
denotes the load-control vector, and $z(\cdot)$ is a function that affects the impedance according to the specific load implementation technology.\footnote{A narrowband flat-fading system operating at carrier frequency $f_{\mathrm c}$ is considered, and the frequency argument is omitted for notational simplicity.}
To avoid power dissipation, we impose that the load is purely reactive, i.e., $z(\theta_n)=\jmath\theta_n,~n\in \mathcal{I}_{N_\mathrm{S}}$ where $\mathcal{I}_{N_\mathrm{S}} = \left\{ {1,2, \ldots ,N_\mathrm{S}} \right\}$.

The DSA is modeled as a linear $N$-port EM network. Its intrinsic impedance matrix is partitioned as
\begin{equation}
\label{defineZ}
   {\boldsymbol{Z}} = \left[ {\begin{array}{*{20}{c}}
  {{{\boldsymbol{Z}}_{{\mathrm{AA}}}}}&{{{\boldsymbol{Z}}_{{\mathrm{AS}}}}} \\ 
  {{{\boldsymbol{Z}}_{{\mathrm{SA}}}}}&{{{\boldsymbol{Z}}_{{\mathrm{SS}}}}} 
\end{array}} \right] \in {\mathbb{C}^{N \times N}}
\end{equation}
where ${{\boldsymbol{Z}}_{{\mathrm{AA}}}} \in {\mathbb{C}^{{N_{\mathrm{A}}} \times {N_{\mathrm{A}}}}}$ and ${{\boldsymbol{Z}}_{{\mathrm{SS}}}} \in {\mathbb{C}^{{N_{\mathrm{S}}} \times {N_{\mathrm{S}}}}}$ describe the self- and mutual impedances among the active elements and the passive scattering elements, respectively;  ${{\boldsymbol{Z}}_{{\mathrm{AS}}}} \in {\mathbb{C}^{{N_{\mathrm{A}}} \times {N_{\mathrm{S}}}}}$ and ${{\boldsymbol{Z}}_{{\mathrm{SA}}}} \in {\mathbb{C}^{{N_{\mathrm{S}}} \times {N_{\mathrm{A}}}}}$ characterize the mutual coupling between the active and passive elements.
Let
    $\boldsymbol{i}
    =
    \begin{bmatrix}
        \boldsymbol{i}_{\mathrm{A}}\\ \boldsymbol{i}_{\mathrm{S}}
    \end{bmatrix}
    \in \mathbb{C}^{N\times 1}$
denote the current vector flowing through all the DSA elements, where ${{\boldsymbol{i}}_{\mathrm{A}}} \in {\mathbb{C}^{{N_{\mathrm{A}}}\times 1}}$ and ${{\boldsymbol{i}}_{\mathrm{S}}} \in {\mathbb{C}^{{N_{\mathrm{S}}}\times 1}}$ are the currents of the active and scattering elements, respectively.
According to \cite{Dar:J26}, the input impedance matrix observed at the active ports is
\begin{equation}
\label{DefineZ_A}
{{\boldsymbol{Z}}_{\mathrm{A}}}(\boldsymbol{\theta}) = {{\boldsymbol{Z}}_{{\mathrm{AA}}}} - {{\boldsymbol{Z}}_{{\mathrm{AS}}}}{\big( {{{\boldsymbol{Z}}_{{\mathrm{SS}}}} + {{\boldsymbol{Z}}_{\mathrm{S}}}}(\boldsymbol{\theta}) \big)^{ - 1}}{{\boldsymbol{Z}}_{{\mathrm{SA}}}}.
\end{equation}
Let ${{\boldsymbol{v}}_{\mathrm{G}}} \in {\mathbb{C}^{{N_{\mathrm{A}}}\times 1}}$ denote the vector of open-circuit voltages generated by the $N_\mathrm{A}$ RF chains. The current distribution over the entire DSA can be expressed as
\begin{equation}
\label{Definei}
{\boldsymbol{i}} = {{\boldsymbol{W}}_{{\mathrm{EM}}}}(\boldsymbol{\theta}){{\boldsymbol{v}}_{\mathrm{G}}}
\end{equation}
where ${{\boldsymbol{W}}_{{\mathrm{EM}}}} \in {\mathbb{C}^{N \times {N_{\mathrm{A}}}}}$ is the EM processing matrix of the DSA given by
\begin{equation}
\label{DefineWEM}
\boldsymbol{W}_{\mathrm{EM}}(\boldsymbol{\theta})
=
\frac{1}{\jmath 2\sqrt{R}}
\begin{bmatrix}
\boldsymbol{\Phi}(\boldsymbol{\theta})\\
-\big(\boldsymbol{Z}_{\mathrm{SS}}
+\boldsymbol{Z}_{\mathrm{S}}(\boldsymbol{\theta})\big)^{-1}
\boldsymbol{Z}_{\mathrm{SA}}
\boldsymbol{\Phi}(\boldsymbol{\theta})
\end{bmatrix}.
\end{equation}
Here, $\boldsymbol{\Phi}(\boldsymbol{\theta})=\Re\{\boldsymbol{Z}_{\mathrm{A}}(\boldsymbol{\theta})\}^{-\frac{1}{2}}$,
${\Re {{\{ {{\boldsymbol{Z}}_{\mathrm{A}}}(\boldsymbol\theta)\} }}}$ is positive definite and $R$ denotes the internal resistance of each RF chain.\footnote{We assume an ideal adaptive matching network that is reconfigured according to $\boldsymbol{\theta}$, such that the available RF-chain power is fully transferred to the DSA.}

Equation \eqref{Definei} establishes the coupling between baseband/RF excitation design and EM-domain radiation. In particular, the columns of $\boldsymbol{W}_{\mathrm{EM}}(\boldsymbol{\theta})$ characterize the coupled current distributions excited through different RF-chain inputs. 
Consequently, by jointly designing the RF-chain excitations and the common DSA load configuration, different input streams can be mapped into distinct EM radiation modes. This property will be exploited in the following to simultaneously synthesize a confidential-information mode and multiple jamming modes for PLS.

\section{Secure Communication System Modeling}

In this section, we develop the secure communication model for the considered DSA-enabled system. By exploiting the multifunctional EM-processing capability of the DSA, confidential transmission and spatial jamming are jointly characterized under different assumptions on Eve’s CSI.

\subsection{Multifunctional Secure Electromagnetic Transmission}

We consider a PLS communication system where a DSA-enabled transmitter, Alice, communicates with a legitimate single-antenna receiver, Bob, in the presence of a potential single-antenna eavesdropper, Eve. 
Bob and Eve are assumed to lie outside the reactive near-field loading region of the DSA and are therefore modeled through external propagation channels rather than as part of the intrinsic DSA network.
We next exploit the multi-input EM-processing capability of the DSA to simultaneously generate a confidential mode and multiple jamming modes. We assume $N_{\mathrm{A}}\geq 2$ and introduce $N_{\mathrm{J}}$ independent AN streams, where $1\leq N_{\mathrm{J}}\leq N_{\mathrm{A}}-1$.

At each channel use, the baseband excitation vector is defined as
    $\boldsymbol{x}
    =
    \begin{bmatrix}
        s \\ \boldsymbol{a}
    \end{bmatrix}
    \in
    \mathbb{C}^{L\times 1}$
where $L=N_{\mathrm{J}}+1$.
The confidential information stream is modeled using normalized Gaussian signaling, i.e., $s\sim\mathcal{CN}(0,1)$, and
    $\boldsymbol{a}
    =
    [a_1,\ldots,a_{N_{\mathrm{J}}}]^{\mathsf T} \in \mathbb{C}^{N_{\mathrm{J}}\times 1}$
collects $N_{\mathrm{J}}$ independent jamming symbols where ${a_i} \sim \mathcal{C}\mathcal{N}(0,1),~i \in \left\{ {1,2, \ldots ,N_{\mathrm{J}}} \right\}$.
The confidential 
symbol and the jamming vector are statistically independent.

We consider a linear digital processing block at baseband that maps the confidential information stream and the $N_{\mathrm{J}}$ AN streams to the inputs of the $N_{\mathrm{A}}$ RF chains feeding the DSA.
The corresponding digital processing matrix is structured as
\begin{equation}
\label{DefineWD}
    \boldsymbol{W}_{\mathrm{D}}
    =
    \begin{bmatrix}
        \boldsymbol{w}_{\mathrm{s}} &
        \boldsymbol{W}_{\mathrm{J}}
    \end{bmatrix}
    \in
    \mathbb{C}^{N_{\mathrm{A}}\times L}
\end{equation}
where
$\boldsymbol{w}_{\mathrm{s}}
\in\mathbb{C}^{N_{\mathrm{A}}\times1}$
is associated with the confidential information stream and
  $  \boldsymbol{W}_{\mathrm{J}}
    =
    \begin{bmatrix}
        \boldsymbol{w}_{\mathrm{J},1} &
        \cdots &
        \boldsymbol{w}_{\mathrm{J},N_{\mathrm{J}}}
    \end{bmatrix}
    \in \mathbb{C}^{N_{\mathrm{A}}\times N_{\mathrm{J}}}$
contains the digital excitation vectors associated with the AN streams.
Accordingly, the open-circuit voltage vector $\boldsymbol{v}_{\mathrm{G}} \in \mathbb{C}^{N_{\mathrm{A}}\times 1}$ generated by the RF chains is
\begin{align}
\label{DefineVG}
    \boldsymbol{v}_{\mathrm{G}}
=
    \boldsymbol{W}_{\mathrm{D}}\boldsymbol{x}
=
    \boldsymbol{w}_{\mathrm{s}}s
    +
    \boldsymbol{W}_{\mathrm{J}}\boldsymbol{a}.
\end{align}
Substituting \eqref{DefineVG} into \eqref{Definei}, the resulting current $\boldsymbol{i} \in \mathbb{C}^{N\times 1}$ over the DSA becomes
\begin{align}
\label{SecureCurrent}
    \boldsymbol{i}
=
    \boldsymbol{W}_{\mathrm{EM}}(\boldsymbol{\theta})
    \boldsymbol{w}_{\mathrm{s}}s
    +
    \boldsymbol{W}_{\mathrm{EM}}(\boldsymbol{\theta})
    \boldsymbol{W}_{\mathrm{J}}\boldsymbol{a}.
\end{align}
For notational convenience, we define $\boldsymbol{q}_{\mathrm{s}}\in \mathbb{C}^{N\times 1}$ and $ \boldsymbol{Q}_{\mathrm{J}}\in \mathbb{C}^{N\times N_{\mathrm{J}}}$ given by
    $\boldsymbol{q}_{\mathrm{s}}(\boldsymbol{\theta})
    \triangleq
    \boldsymbol{W}_{\mathrm{EM}}(\boldsymbol{\theta})
    \boldsymbol{w}_{\mathrm{s}}$,
    $
    \boldsymbol{Q}_{\mathrm{J}}(\boldsymbol{\theta})
    \triangleq
    \boldsymbol{W}_{\mathrm{EM}}(\boldsymbol{\theta})
    \boldsymbol{W}_{\mathrm{J}}$.
Here, $\boldsymbol{q}_{\mathrm{s}}(\boldsymbol{\theta})$ represents the confidential mode, while the columns of $\boldsymbol{Q}_{\mathrm{J}}(\boldsymbol{\theta})$ represent $N_\mathrm{J}$ jamming modes.
Hence, \eqref{SecureCurrent} can be compactly 
written as
    $\boldsymbol{i}
    =
    \boldsymbol{q}_{\mathrm{s}}(\boldsymbol{\theta})s
    +
    \boldsymbol{Q}_{\mathrm{J}}(\boldsymbol{\theta})
    \boldsymbol{a}$.
The received signal at Bob is therefore given by
\begin{align}
    y_{\mathrm{B}}
=
    \boldsymbol{h}_{\mathrm{B}}\boldsymbol{i}
    +n_{\mathrm{B}}
=
    \label{ReceivedBob2}
    \boldsymbol{h}_{\mathrm{B}}
    \boldsymbol{q}_{\mathrm{s}}(\boldsymbol{\theta})s
    +
    \boldsymbol{h}_{\mathrm{B}}
    \boldsymbol{Q}_{\mathrm{J}}(\boldsymbol{\theta})
    \boldsymbol{a}
    +
    n_{\mathrm{B}}
\end{align}
where $\boldsymbol h_{\mathrm B}\in\mathbb C^{1\times N}$ denotes the transimpedance channel from the DSA to Bob, and
$n_{\mathrm{B}}\sim\mathcal{CN}(0,\sigma_{\mathrm{B}}^2)$ is the additive white Gaussian noise (AWGN) at Bob.

In the following, two cases are considered for Eve. In the first case, Eve is assumed to be located within a predefined region, where the channel responses corresponding to multiple candidate locations are available. In the second case, only the statistical characteristic of Eve's channel is assumed to be known.\footnote{Although perfect instantaneous CSI of Eve is assumed in a number of PLS studies for tractable design or benchmarking purposes \cite{gao2023secure,hua2023secure,albayrak2025secure}, this assumption is generally difficult to justify for a passive eavesdropper, which typically does not participate in channel estimation or CSI feedback \cite{shi2024optimization}. Therefore, we do not consider the case where the instantaneous CSI corresponding to Eve's actual location is perfectly known at Alice.}

\subsection{Case 1: Location-Dependent CSI of Eve}
The exact location of Eve is unknown to Alice, while it is assumed that a possible eavesdropping region $\Omega_{\mathrm E}$ is known.\footnote{CSI can be obtained through offline channel sounding or EM field measurements before secure transmission. Specifically, the potential eavesdropping region is discretized into multiple candidate locations, and the channel responses from the transmitter to these locations can be measured and stored as a CSI database \cite{karas2016physical,xiao2025robust}. During transmission, although the exact position of Eve remains unknown, the transmitter can exploit the pre-acquired CSI corresponding to all possible locations to design secure EM responses \cite{harman2023physical,khaloopour2025ckm}.}
To characterize the spatial security performance over $\Omega_{\mathrm E}$, we introduce $T_{\mathrm E}$ test points
    $\mathcal T_{\mathrm E}
    =
    \{
    \boldsymbol r_{\mathrm E,1},\boldsymbol r_{\mathrm E,2},
    \ldots,
    \boldsymbol r_{\mathrm E,T_{\mathrm E}}
    \}$
where $\boldsymbol{r}_{\mathrm{E},t}$ denotes the position of the $t$-th test point. These test points are used to characterize the spatial EM response over the region in which Eve may appear. 
Let $\boldsymbol h_{\mathrm E,t}\in\mathbb C^{1\times N}$ denote the transimpedance channels from the DSA to the $t$-th eavesdropping test point, which are collected as
    $\boldsymbol H_{\mathrm E}
    =
    [
    \boldsymbol h_{\mathrm E,1}^\mathsf{T},
    \ldots,
    \boldsymbol h_{\mathrm E,T_{\mathrm E}}^\mathsf{T}
    ]^{\mathsf T}
    \in
    \mathbb C^{T_{\mathrm E}\times N}$.

Similarly to (\ref{ReceivedBob2}), if Eve is located at the $t$-th test point $\boldsymbol{r}_{\mathrm{E},t}\in\mathcal{T}_{\mathrm{E}}$, its received signal is
\begin{align}
\label{ReceivedEvePoint}
    y_{\mathrm{E},t}=
    \boldsymbol{h}_{\mathrm{E},t}
    \boldsymbol{q}_{\mathrm{s}}(\boldsymbol{\theta})s
    +
    \boldsymbol{h}_{\mathrm{E},t}
    \boldsymbol{Q}_{\mathrm{J}}(\boldsymbol{\theta})
    \boldsymbol{a}
    +
    n_{\mathrm{E},t},
    \quad
    t \in \mathcal{I}_{T_\mathrm{E}}
\end{align}
where
$n_{\mathrm{E},t}\sim\mathcal{CN}(0,\sigma_{\mathrm{E}}^2)$, $\mathcal{I}_{T_\mathrm{E}} = \left\{ {1,2, \ldots ,T_\mathrm{E}} \right\}$.
For compactness, the signals corresponding to all the potential eavesdropping 
locations can be stacked as
\begin{equation}
\label{ReceivedEveRegion}
    \boldsymbol{y}_{\mathrm{E}}
    =
    \boldsymbol{H}_{\mathrm{E}}
    \boldsymbol{q}_{\mathrm{s}}(\boldsymbol{\theta})s
    +
    \boldsymbol{H}_{\mathrm{E}}
    \boldsymbol{Q}_{\mathrm{J}}(\boldsymbol{\theta})
    \boldsymbol{a}
    +
    \boldsymbol{n}_{\mathrm{E}}.
\end{equation}
% The stacked representation in \eqref{ReceivedEveRegion} is introduced only 
% to characterize the spatial EM response over the potential eavesdropping 
% region and does not imply cooperation among multiple eavesdroppers.

To reveal the multifunctional EM-processing structure more explicitly, 
define the composite channel matrix
    $\boldsymbol{H}_{\mathrm{c}}
    =
    \begin{bmatrix}
        \boldsymbol{h}_{\mathrm{B}}\\
        \boldsymbol{H}_{\mathrm{E}}
    \end{bmatrix}
    \in
    \mathbb{C}^{(T_{\mathrm{E}}+1)\times N}$.
The corresponding end-to-end EM transfer matrix is
\begin{align}
\label{DefineG}
    \boldsymbol{H}
    (\boldsymbol{\theta},\boldsymbol{W}_{\mathrm{D}})
    &\triangleq
    \boldsymbol{H}_{\mathrm{c}}
    \boldsymbol{W}_{\mathrm{EM}}(\boldsymbol{\theta})
    \boldsymbol{W}_{\mathrm{D}}
    \nonumber\\
    &=
    \begin{bmatrix}
    \boldsymbol{h}_{\mathrm{B}}
    \boldsymbol{q}_{\mathrm{s}}(\boldsymbol{\theta})
    &
    \boldsymbol{h}_{\mathrm{B}}
    \boldsymbol{Q}_{\mathrm{J}}(\boldsymbol{\theta})
    \\[1mm]
    \boldsymbol{H}_{\mathrm{E}}
    \boldsymbol{q}_{\mathrm{s}}(\boldsymbol{\theta})
    &
    \boldsymbol{H}_{\mathrm{E}}
    \boldsymbol{Q}_{\mathrm{J}}(\boldsymbol{\theta})
    \end{bmatrix}.
\end{align}
The $4$ blocks in \eqref{DefineG} have distinct security functions. Specifically, the confidential EM mode is desired to provide a strong response at Bob while suppressing information leakage over $\Omega_{\mathrm{E}}$. In contrast, the jamming EM modes are designed to produce negligible interference at Bob while generating strong spatial interference over the potential eavesdropping region.

\subsection{Case 2: Statistical CSI of Eve}

Since Eve is assumed to operate as a passive eavesdropper and does not participate in channel estimation or CSI feedback, acquiring the instantaneous CSI of the Alice-Eve link at Alice is generally impractical. Therefore, $\boldsymbol{h}_{\mathrm{E}}$ is modeled as a random channel vector following a known distribution, while its instantaneous realization remains unavailable to Alice.\footnote{The assumption that only the statistical CSI of a passive eavesdropper is available is commonly adopted in PLS studies\cite{liu2022minimization,shi2023optimization}. Such channel statistics can be obtained offline from long-term channel sounding or historical measurements in the deployment environment, or inferred from a calibrated stochastic propagation model.}
Accordingly, the received signal at Eve is expressed as
\begin{align}
    y_{\mathrm{E}}=
    \boldsymbol{h}_{\mathrm{E}}
    \boldsymbol{q}_{\mathrm{s}}(\boldsymbol{\theta})s
    +
    \boldsymbol{h}_{\mathrm{E}}
    \boldsymbol{Q}_{\mathrm{J}}(\boldsymbol{\theta})
    \boldsymbol{a}
    +
    n_{\mathrm{E}}
\end{align}
where $\boldsymbol{h}_{\mathrm{E}}\in\mathbb{C}^{1\times N}$ denotes the transimpedance vector of the Alice-Eve link, and $n_{\mathrm{E}}$ denotes the AWGN at Eve with variance $\sigma_{\mathrm{E}}^{2}$.

% following the commonly adopted statistical-CSI assumption in physical-layer security studies, we assume that Alice has no knowledge of the instantaneous realization of the Eve channel but knows its statistical distribution \cite{shi2024optimization}. Specifically, 

\section{Secure Transmission Design for Case 1}
In this section, we investigate secure transmission design for Case 1 by exploiting the location-dependent CSI over the potential eavesdropping region. A security-oriented EM synthesis framework is developed to jointly design the digital excitation and DSA configuration for confidential transmission and spatial jamming.

\subsection{Problem Formulation}

The $4$ blocks in \eqref{DefineG} respectively characterize the confidential-signal response at Bob, the jamming leakage to Bob, the confidential-signal leakage over the potential eavesdropping region, and the jamming response over that region. Accordingly, we define the desired security-oriented EM response as
\begin{equation}
\label{TargetEMResponse}
    \boldsymbol{H}^{(\mathrm{tar})}
    =
    \begin{bmatrix}
        \alpha_{\mathrm B}
        &
        \boldsymbol{0}_{1\times N_{\mathrm J}}
        \\[1mm]
        \boldsymbol{0}_{T_{\mathrm E}\times 1}
        &
        \boldsymbol{J}_{\mathrm E}
    \end{bmatrix}
    \in
    \mathbb{C}^{(T_{\mathrm E}+1)\times L}
\end{equation}
where $\alpha_{\mathrm B}>0$ specifies the desired confidential-signal
response at Bob and
$\boldsymbol{J}_{\mathrm E}
\in\mathbb{C}^{T_{\mathrm E}\times N_{\mathrm J}}$
specifies the desired spatial responses of the $N_{\mathrm J}$ jamming
modes over $\Omega_{\mathrm E}$.
The matrix $\boldsymbol{J}_{\mathrm E}$ can be selected according to the
desired jamming coverage. In particular, its rows can be normalized such
that
   $ \left\|
    [\boldsymbol{J}_{\mathrm E}]_{t,:}
    \right\|_2^2
    =
    \rho_{\mathrm J},
    \quad
    t \in \left\{ {1,2, \ldots ,T_\mathrm{E}} \right\}$
where $\rho_{\mathrm J}$ denotes the prescribed jamming-response level. 
This choice provides approximately uniform target jamming intensity over the potential eavesdropping region.

To measure the deviation from the desired secure EM response, we define
the confidential-mode and jamming-mode synthesis errors as
\begin{equation}
\label{SignalError}
    \mathcal{E}_{\mathrm s}
    =
    \left|
        \boldsymbol{h}_{\mathrm B}
        \boldsymbol{q}_{\mathrm s}(\boldsymbol{\theta})
        -
        \alpha_{\mathrm B}
    \right|^2
    +
    \frac{1}{T_{\mathrm E}}
    \left\|
        \boldsymbol{H}_{\mathrm E}
        \boldsymbol{q}_{\mathrm s}(\boldsymbol{\theta})
    \right\|_2^2
\end{equation}
and
\begin{equation}
\label{JammingError}
    \mathcal{E}_{\mathrm J}
    =
    \frac{1}{N_{\mathrm J}}
    \left\|
        \boldsymbol{h}_{\mathrm B}
        \boldsymbol{Q}_{\mathrm J}(\boldsymbol{\theta})
    \right\|_2^2
    +
    \frac{1}{T_{\mathrm E}N_{\mathrm J}}
    \left\|
        \boldsymbol{H}_{\mathrm E}
        \boldsymbol{Q}_{\mathrm J}(\boldsymbol{\theta})
        -
        \boldsymbol{J}_{\mathrm E}
    \right\|_{\mathrm F}^2 .
\end{equation}
The two terms respectively enforce the desired confidential and jamming
responses at Bob and over the potential eavesdropping region. The overall
synthesis loss is then defined as
\begin{equation}
\label{TotalSynthesisLoss}
    \mathcal{E}
    =
    \mu\mathcal{E}_{\mathrm s}
    +
    (1-\mu)\mathcal{E}_{\mathrm J},
    \quad
    0<\mu<1
\end{equation}
where $\mu$ balances the confidential-mode and jamming-mode synthesis.

Since
$\mathbb{E}\{\boldsymbol{x}\boldsymbol{x}^{\mathsf H}\}
=
\boldsymbol{I}_{L}$,
the available transmit power at the RF-chain outputs is
    $P_{\mathrm T}
    =
    \frac{
    \mathbb{E}\{
        \boldsymbol{v}_{\mathrm G}^{\mathsf H}
        \boldsymbol{v}_{\mathrm G}
    \}
    }{4R}
    =
    \frac{
        \|\boldsymbol{w}_{\mathrm s}\|_2^2
        +
        \|\boldsymbol{W}_{\mathrm J}\|_{\mathrm F}^2
    }{4R}$.
Accordingly, the available transmit-power constraint is
    $\frac{
        \|\boldsymbol{w}_{\mathrm s}\|_2^2
        +
        \|\boldsymbol{W}_{\mathrm J}\|_{\mathrm F}^2
    }{4R}
    \leq
    P_{\max}$
where $P_{\max}$ denotes the maximum available RF-chain transmit power.
Moreover, we define the feasible load set as
\begin{equation}
\label{FeasibleLoadSet}
\begin{split}
    \mathcal{Z}_{\mathrm S}
    =
    \{\jmath
    \operatorname{diag}
    (\theta_1,\ldots,\theta_{N_{\mathrm S}})
    :
    \theta_n\in[\theta_{\min},\theta_{\max}],
    \;
    n \in \mathcal{I}_{N_{\mathrm S}}
    \}
\end{split}
\end{equation}
where $\mathcal{I}_{N_{\mathrm S}}=\left\{ {1,2, \ldots ,N_\mathrm{S}} \right\}$.

Based on the preceding definitions, the digital excitation matrix and the DSA load configuration are jointly designed by solving
\begin{subequations}
\label{P1}
\begin{align}
\underset{
    \boldsymbol{W}_{\mathrm D},
    \boldsymbol{\theta}
}{\operatorname{minimize}}
\quad
&
\mathcal{E}
\label{P1a}
\\
\operatorname{subject~to}
\quad
&
\left\|\boldsymbol{w}_\mathrm{s}\right\|_{2}^{2}
+
\left\|\boldsymbol{W}_\mathrm{J}\right\|_\mathrm{F}^{2}
\leq
4RP_{\max}
\label{P1b}
\\
&
\boldsymbol{Z}_{\mathrm S}(\boldsymbol{\theta})
\in
\mathcal{Z}_{\mathrm S}.
\label{P1c}
\end{align}
\end{subequations}
The problem in (\ref{P1}) is generally nonconvex because
$\boldsymbol{W}_{\mathrm{EM}}(\boldsymbol{\theta})$ depends nonlinearly on
the tunable loads through
$(\boldsymbol{Z}_{\mathrm{SS}}+
\boldsymbol{Z}_{\mathrm S}(\boldsymbol{\theta}))^{-1}$ and the
load-dependent input impedance matrix. Moreover,
$\boldsymbol{W}_{\mathrm D}$ and $\boldsymbol{\theta}$ are coupled in the
EM synthesis loss. An alternating optimization strategy will therefore be
developed in Section IV-C.

\subsection{Security Performance Characterization}
\label{subsec:pls_connection}

The problem in \eqref{P1} differs from conventional PLS designs that directly optimize SINR or secrecy-rate metrics. Instead, it exploits the multifunctional EM processing capability of the DSA to directly synthesize a confidential-information mode and multiple jamming modes with desired spatial responses. In this subsection, we establish the connection between the proposed EM-domain synthesis criterion and conventional PLS performance metrics.

Suppose that Eve is located at the $t$-th test point, $t\in \left\{ {1,2, \ldots ,T_\mathrm{E}} \right\}$. According to the received signal models in \eqref{ReceivedBob2} and \eqref{ReceivedEvePoint}, the corresponding SINRs at Bob and Eve are given by
\begin{align}
\gamma_\mathrm{B}
&=
\frac{
    \left|\boldsymbol{h}_\mathrm{B}\boldsymbol{q}_\mathrm{s}(\boldsymbol{\theta})\right|^2
}{
    \left\|\boldsymbol{h}_\mathrm{B}\boldsymbol{Q}_\mathrm{J}(\boldsymbol{\theta})\right\|_2^2
    +\sigma_\mathrm{B}^2
}
\label{eq:gammaB_case1}
\\
\gamma_{\mathrm{E},t}
&=
\frac{
    \left|\boldsymbol{h}_{\mathrm{E},t}\boldsymbol{q}_\mathrm{s}(\boldsymbol{\theta})\right|^2
}{
    \left\|\boldsymbol{h}_{\mathrm{E},t}\boldsymbol{Q}_\mathrm{J}(\boldsymbol{\theta})\right\|_2^2
    +\sigma_\mathrm{E}^2
}.
\label{eq:gammaEt_case1}
\end{align}
The following lemma shows that the two EM synthesis errors
$\mathcal{E}_\mathrm{s}$ and $\mathcal{E}_\mathrm{J}$ directly control the legitimate-link
SINR and the eavesdropping SINRs.

\textit{Lemma 1:}
\label{prop:sinr_bounds}
For any feasible $\boldsymbol{W}_\mathrm{D}$ and $\boldsymbol{\theta}$, the SINR at Bob is lower bounded as
\begin{align}
\gamma_\mathrm{B}
\ge
\underline{\gamma}_\mathrm{B}(\mathcal{E}_\mathrm{s},\mathcal{E}_\mathrm{J})
\triangleq
\frac{
    \left[
        \alpha_\mathrm{B}-\sqrt{\mathcal{E}_\mathrm{s}}
    \right]_+^2
}{
    N_\mathrm{J}\mathcal{E}_\mathrm{J}+\sigma_\mathrm{B}^2
}
\label{eq:gammaB_lower_bound}
\end{align}
where $[x]_+\triangleq\max\{x,0\}$. Moreover, the SINR at every
eavesdropping test point satisfies
\begin{equation}
\gamma_{\mathrm{E},t}
\le
\overline{\gamma}_\mathrm{E}(\mathcal{E}_\mathrm{s},\mathcal{E}_\mathrm{J})
\triangleq
\frac{
    T_\mathrm{E}\mathcal{E}_\mathrm{s}
}{
    \left[
        \sqrt{\rho_\mathrm{J}}
        -
        \sqrt{T_\mathrm{E} N_\mathrm{J}\mathcal{E}_\mathrm{J}}
    \right]_+^2
    +\sigma_\mathrm{E}^2
},
\quad
t\in \mathcal{I}_{T_\mathrm{E}}.
\label{eq:gammaE_upper_bound}
\end{equation}

\textit{Proof:}
The proof is given in Appendix A. \qed

\textit{Lemma 1} shows that accurate synthesis of the desired security-oriented EM response has a direct communication-level interpretation. Specifically, a small confidential-mode synthesis error $\mathcal{E}_\mathrm{s}$ guarantees a sufficiently strong confidential signal at Bob while limiting its leakage toward all the considered eavesdropping locations. Likewise, a small jamming-mode synthesis error $\mathcal{E}_\mathrm{J}$ suppresses AN leakage toward Bob while ensuring a sufficiently strong jamming response over the potential eavesdropping region.
The connection can be further expressed directly in terms of the overall objective $\mathcal{E}$ in \eqref{TotalSynthesisLoss}.

\textit{Corollary 1:}
\label{cor:secrecy_bound}
For $0<\mu<1$, since
$\mathcal{E}
=
\mu\mathcal{E}_\mathrm{s}+(1-\mu)\mathcal{E}_\mathrm{J}$
it follows that
    $\mathcal{E}_\mathrm{s}\le\frac{\mathcal{E}}{\mu}$ and  $\mathcal{E}_\mathrm{J}\le\frac{\mathcal{E}}{1-\mu}$.
Consequently,
\begin{align}
\gamma_\mathrm{B}
&\ge
\underline{\gamma}_\mathrm{B}(\mathcal{E})
\triangleq
\frac{
    \left[
        \alpha_\mathrm{B}-\sqrt{ \dfrac{\mathcal{E}}{\mu}}
    \right]_+^2
}{
    \dfrac{N_\mathrm{J}\mathcal{E}}{1-\mu}
    +\sigma_\mathrm{B}^2
}
\label{eq:gammaB_E_bound}
\\
\gamma_{\mathrm{E},t}
&\le
\overline{\gamma}_\mathrm{E}(\mathcal{E})
\triangleq
\frac{
    \dfrac{T_\mathrm{E}\mathcal{E}}{\mu}
}{
    \left[
        \sqrt{\rho_\mathrm{J}}
        -
        \sqrt{
            \dfrac{T_\mathrm{E} N_\mathrm{J}\mathcal{E}}{1-\mu}
        }
    \right]_+^2
    +\sigma_\mathrm{E}^2
},
\quad t\in \mathcal{I}_{T_\mathrm{E}}.
\label{eq:gammaE_E_bound}
\end{align}
Accordingly, the secrecy rate at the $t$-th test point
$R_{\mathrm{s},t}
=
\left[
    \log_2(1+\gamma_\mathrm{B})
    -
    \log_2(1+\gamma_{\mathrm{E},t})
\right]_+$
admits the uniform lower bound
$\underline{R}_\mathrm{s}(\mathcal{E})
\triangleq
\left[
    \log_2\!\big(
        1+\underline{\gamma}_\mathrm{B}(\mathcal{E})
    \big)
    -
    \log_2\!\big(
        1+\overline{\gamma}_\mathrm{E}(\mathcal{E})
    \big)
\right]_+,~
t\in \mathcal{I}_{T_\mathrm{E}}$.

The theoretical link between this EM synthesis criterion and classical PLS metrics is rigorously established by \textit{Lemma 1} and \textit{Corollary 1}: reducing the synthesis errors tightens the lower bound on Bob's SINR and the upper bounds on Eve's regional SINRs, thereby maximizing a uniform lower bound $\underline{R}_s(\mathcal{E})$ on the achievable secrecy rate across all test locations. Although minimizing the synthesis loss is not strictly equivalent to maximizing the exact secrecy rate, it offers two compelling advantages over direct regional secrecy-rate maximization or weighted legitimate-rate--leakage utilities. First, from an EM-processing perspective, scalar rate or capacity objectives only depend on aggregate signal and interference powers, whereas~(\ref{P1}) enables explicit mode-by-mode shaping of the coupled current distributions, enforcing a desired multi-mode spatial jamming profile $\boldsymbol J_\mathrm{E}$ with prescribed spatial diversity across $\Omega_\mathrm E$. Second, from an algorithmic perspective, directly optimizing worst-case regional secrecy rates or weighted rate differences over $T_\mathrm E$ locations leads to nonsmooth max-min or nonconvex fractional programs that remain nonconvex even when $\boldsymbol\theta$ is fixed. In contrast, the weighted least-squares structure of~(\ref{P1}) renders the digital-excitation subproblem a tractable convex quadratic program, admitting a semi-closed-form KKT update via simple bisection and substantially facilitating alternating optimization with the nonlinear DSA loads.

\subsection{Alternating Optimization Algorithm}

We adopt an alternating optimization (AO) method to iteratively optimize the digital excitation and DSA load configuration.

\subsubsection{Digital Excitation Update}

For fixed $\boldsymbol{\theta}$, define
\begin{equation}
\boldsymbol{A}
\triangleq
\begin{bmatrix}
\boldsymbol{h}_{B}\boldsymbol{W}_{\mathrm{EM}}(\boldsymbol{\theta})
\\
T_\mathrm{E}^{-\frac{1}{2}}
\boldsymbol{H}_\mathrm{E}\boldsymbol{W}_{\mathrm{EM}}(\boldsymbol{\theta})
\end{bmatrix}
\end{equation}
and
\begin{align}
\boldsymbol{b}_\mathrm{s}
\triangleq
\begin{bmatrix}
\alpha_\mathrm{B}
\\
\boldsymbol{0}_{T_\mathrm{E}\times 1}
\end{bmatrix}, \qquad
\boldsymbol{B}_\mathrm{J}
\triangleq
\begin{bmatrix}
\boldsymbol{0}_{1\times N_\mathrm{J}}
\\
T_\mathrm{E}^{-1/2}\boldsymbol{J}_\mathrm{E}
\end{bmatrix}.
\end{align}
Then, the problem in (\ref{P1}) becomes
\begin{subequations}
\label{P2}
\begin{align}
\underset{\boldsymbol{w}_\mathrm{s},\boldsymbol{W}_\mathrm{J}}{\operatorname{minimize}}
\quad &
\mu
\left\|
\boldsymbol{A}\boldsymbol{w}_\mathrm{s}-\boldsymbol{b}_\mathrm{s}
\right\|_{2}^{2}
+
\frac{1-\mu}{N_\mathrm{J}}
\left\|
\boldsymbol{A}\boldsymbol{W}_\mathrm{J}-\boldsymbol{B}_\mathrm{J}
\right\|_\mathrm{F}^{2}
\\
\operatorname{subject~to}
\quad &
\left\|\boldsymbol{w}_\mathrm{s}\right\|_{2}^{2}
+
\left\|\boldsymbol{W}_\mathrm{J}\right\|_\mathrm{F}^{2}
\leq
4RP_{\max}.
\end{align}
\end{subequations}

\textit{Lemma 2:}
For a Lagrange multiplier $\lambda\geq0$, the solution of the problem in (\ref{P2}) is
\begin{align}
\label{P2_problem}
\boldsymbol{w}_\mathrm{s}(\lambda)
&=
\left(
\mu\boldsymbol{A}^\mathsf{H}\boldsymbol{A}
+
\lambda\boldsymbol{I}_{N_\mathrm{A}}
\right)^{-1}
\mu\boldsymbol{A}^\mathsf{H}\boldsymbol{b}_\mathrm{s}\\
\label{P2_st}
\boldsymbol{W}_\mathrm{J}(\lambda)
&=
\left(
\frac{1-\mu}{N_\mathrm{J}}\boldsymbol{A}^\mathsf{H}\boldsymbol{A}
+
\lambda\boldsymbol{I}_{N_\mathrm{A}}
\right)^{-1}
\frac{1-\mu}{N_\mathrm{J}}\boldsymbol{A}^\mathsf{H}\boldsymbol{B}_\mathrm{J}.
\end{align}
If $\lambda=0$ satisfies the power constraint, the corresponding
solution is adopted. Otherwise, $\lambda$ is determined by bisection
such that
$\left\|\boldsymbol{w}_\mathrm{s}(\lambda)\right\|_{2}^{2}
+
\left\|\boldsymbol{W}_\mathrm{J}(\lambda)\right\|_\mathrm{F}^{2}
=
4RP_{\max}$.

\textit{Proof:} The proof is given in Appendix B.\qed

\subsubsection{DSA Load Update}

For fixed $\boldsymbol{W}_\mathrm{D}$, the DSA loads are updated by solving
\begin{subequations}
\begin{align}
\underset{\boldsymbol{\theta}}{\operatorname{minimize}}
\quad &
\mathcal{E}
\\
\operatorname{subject~to}
\quad &
\theta_{\min}
\leq
\theta_{n}
\leq
\theta_{\max},
\qquad
n\in\mathcal{I}_{N_\mathrm{S}}.
\end{align}
\end{subequations}
Due to the nonlinear dependence of $\boldsymbol{W}_{\mathrm{EM}}(\boldsymbol \theta)$ on $\boldsymbol{\theta}$, the load-update subproblem is solved using a projected-gradient method with analytical gradients and Armijo backtracking line search, where each update is projected onto the feasible load interval.

\subsubsection{AO Procedure}

Starting from a feasible $\boldsymbol{\theta}^{(0)}$, the digital excitation and DSA loads are alternately updated according to the preceding two steps, respectively. The iterations terminate when
$\frac{
\left|
\mathcal{E}^{(\ell+1)}-\mathcal{E}^{(\ell)}
\right|
}{
\mathcal{E}^{(\ell)}
}
\leq
\epsilon$
or when the maximum number of iterations is reached. Since each AO step does not increase the objective and $\mathcal{E}\geq0$, the objective sequence converges.

% Unlike conventional AN-aided secure transmission, the proposed DSA-enabled framework introduces additional reconfigurable EM-domain design DoF through the tunable scatterer loads. By jointly optimizing the digital excitations and the DSA configuration, the information-bearing and jamming streams can be mapped into security-oriented EM radiation modes. This enlarged design space provides additional flexibility to enhance the desired signal at the legitimate receiver while suppressing information leakage and strengthening artificial interference over the potential eavesdropping region.

\section{Secure Transmission Design for Case 2}

In this section, we extend the DSA-enabled secure transmission framework to Case 2, where only the statistical CSI of Eve is available. Accordingly, the design is formulated in terms of secrecy outage probability (SOP), and a shared-load current-space optimization framework is developed to jointly optimize the confidential and jamming excitations and the DSA loads.

\subsection{Problem Formulation}

Assuming Gaussian signaling and that both receivers treat AN as interference, the achievable information rate of Bob and Eve is given by
\begin{align}
\label{RBob}
R_\mathrm{B} = {\log _2}\big(1 + {\gamma _\mathrm{B}}\big),\qquad
R_\mathrm{E} = {\log _2}\big(1 + {\gamma _\mathrm{E}}\big)
\end{align}
respectively, where $\gamma_\mathrm{B}$ is shown in (\ref{eq:gammaB_case1}) and
\begin{align}
\label{SINRBob}
{\gamma _\mathrm{E}} = \frac{{{{\left| {{{\boldsymbol{h}}_\mathrm{E}}{{\boldsymbol{q}}_{\mathrm{s}}(\boldsymbol{\theta})}} \right|}^2}}}{{{{\left\| {{{\boldsymbol{h}}_\mathrm{E}}{{\boldsymbol{Q}}_{\mathrm{J}}(\boldsymbol{\theta})}} \right\|}^2} + \sigma _\mathrm{E}^2}}
\end{align}
denotes the received SINR. 

We consider the case in which Alice does not know Eve’s instantaneous transimpedance channel but knows its statistical distribution. This assumption is relevant when Eve remains passive and its instantaneous CSI cannot be estimated, while long-term channel statistics can be obtained from prior measurements or a propagation model. Let ${{\boldsymbol{h}}_{\mathrm{E}}} \sim {p_{\mathrm{E}}}$ denote Eve’s random transimpedance channel with known probability distribution ${p_{\mathrm{E}}}$. Bob’s instantaneous CSI is assumed to be available at Alice.
For a prescribed target secrecy rate $R_0$, a secrecy outage occurs when the instantaneous secrecy rate is smaller than $R_0$. The SOP is thus defined as 
\begin{equation}
\label{mathcalPout}
{P_{{\mathrm{out}}}}(R_0) = {\Pr _{{{\boldsymbol{h}}_{\mathrm{E}}}}}\big\{ [{{R_{\mathrm{B}}} - {R_{\mathrm{E}}}]_+ < {R_0}} \big\}.
\end{equation}
Accordingly, for a prescribed target secrecy rate $R_0$, Alice jointly designs the confidential-signal precoder, the AN precoder, and the DSA load impedances to minimize the SOP. The corresponding optimization problem is formulated as
\begin{subequations}
\label{P4}
\begin{align}
\underset{
    \boldsymbol{W}_{\mathrm D},
    \boldsymbol{\theta}
}{\operatorname{minimize}}
\quad
&
{\Pr _{{{\boldsymbol{h}}_{\mathrm{E}}}}}\big\{ [{{R_{\mathrm{B}}} - {R_{\mathrm{E}}}]_+ < {R_0}} \big\}
\label{P4a}
\\
\operatorname{subject~to}
\quad
&
\left\|\boldsymbol{w}_\mathrm{s}\right\|_{2}^{2}
+
\left\|\boldsymbol{W}_\mathrm{J}\right\|_\mathrm{F}^{2}
\leq
4RP_{\max}
\label{P4b}
\\
&
\boldsymbol{Z}_{\mathrm S}(\boldsymbol{\theta})
\in
\mathcal{Z}_{\mathrm S}.
\label{P4c}
\end{align}
\end{subequations}
Problem in (\ref{P4}) is generally nonconvex. Moreover, the probability objective usually does not admit a closed-form expression for a general distribution $p_\mathrm{E}$. Therefore, the SOP can be approximated using channel samples drawn from $p_\mathrm{E}$, leading to a sample-average or scenario-based optimization framework.

\subsection{Shared-Load Current-Space Optimization Algorithm}
\label{subsec:case2_solution}

We develop a shared-load current-space optimization (SLCO) algorithm for Case~$2$. The proposed method jointly updates the active-port currents and the tunable loads by exploiting the multiport structure of the DSA. In particular, the confidential and jamming modes are constrained to share the same load configuration throughout the optimization.

\subsubsection{Equivalent Current-Space Reformulation}

We consider continuously tunable reactive loads $\boldsymbol{Z}_\mathrm{S}(\boldsymbol{\theta})=\jmath\operatorname{diag}(\boldsymbol\theta)\in\mathcal{Z}_\mathrm{S}$ given by \eqref{FeasibleLoadSet}.
Define
\begin{align}
    \boldsymbol K
    &=
    \big(
        \boldsymbol Z_\mathrm{SS}
        +\jmath\operatorname{diag}(\boldsymbol\theta)
    \big)^{-1}\in \mathbb{C}^{ N_\mathrm{S} \times N_\mathrm{S}}
    \label{eq:slco_K}\\
    \boldsymbol B
    &=
    \begin{bmatrix}
        \boldsymbol I_{N_\mathrm{A}}\\
        -\boldsymbol K\boldsymbol Z_\mathrm{SA}
    \end{bmatrix}\in \mathbb{C}^{ N \times N_\mathrm{A}}
    \label{eq:slco_B}\\
    \boldsymbol G
    &=
    \Re\left\{
        \boldsymbol Z_\mathrm{A}(\boldsymbol\theta)
    \right\}\in \mathbb{R}^{ N_\mathrm{A} \times N_\mathrm{A}}
    \label{eq:slco_G}
\end{align}
which satisfy ${{\boldsymbol{i}}_{\mathrm{S}}} =  - {\boldsymbol{K}}{{\boldsymbol{Z}}_{{\mathrm{SA}}}}{{\boldsymbol{i}}_{\mathrm{A}}}$ and ${\boldsymbol{i}} = {\boldsymbol{B}}{{\boldsymbol{i}}_{\mathrm{A}}}$.

Introduce the active-port current coefficient matrix
  $  \boldsymbol U
    =
    \begin{bmatrix}
        \boldsymbol u_\mathrm{s} & \boldsymbol U_\mathrm{J}
    \end{bmatrix}
    \in\mathbb C^{N_\mathrm{A}\times L}$
satisfying ${{\boldsymbol{i}}_{\mathrm{A}}} = {\boldsymbol{Ux}}$.
Thus, the confidential and jamming modes are collected as $\boldsymbol{Q}\in\mathbb{C}^{ N \times L}$ given by
\begin{equation}
    \boldsymbol Q
    \triangleq
    \begin{bmatrix}
        \boldsymbol q_\mathrm{s} & \boldsymbol Q_\mathrm{J}
    \end{bmatrix}
    =
    \boldsymbol B\boldsymbol U.
    \label{eq:slco_Q}
\end{equation}
Under ideal adaptive matching, the digital precoder associated with $(\boldsymbol U,\boldsymbol\theta)$ is
    $\boldsymbol W_\mathrm{D}
    =
    \jmath\,2\sqrt{R}\,
    \boldsymbol G^\frac{1}{2}\boldsymbol U$.
Consequently,
\begin{align}
    \frac{\|\boldsymbol W_\mathrm{D}\|_\mathrm{F}^2}{4R}
    &=
    \operatorname{tr}\left(
        \boldsymbol U^\mathsf{H}
        \boldsymbol G
        \boldsymbol U
    \right)\nonumber\\
    &\triangleq p(\boldsymbol U,\boldsymbol\theta).
    \label{eq:slco_power}
\end{align}
Since $\boldsymbol{G} \succ \boldsymbol{0}$, the mapping between $\boldsymbol{W}_{\mathrm{D}}$ and $\boldsymbol{U}$ is bijective for each fixed load configuration. Hence, the original design can be equivalently reformulated in the current space without changing the feasible set. This current-space representation directly parameterizes the confidential and jamming modes through $\boldsymbol{U}$ and, importantly, avoids differentiating the matrix inverse square root embedded in $\boldsymbol{W}_{\mathrm{EM}}(\boldsymbol{\theta})$.

\subsubsection{Smooth Sample-Based Outage Objective}

Draw $M$ independent channel samples $\{\boldsymbol h_\mathrm{E}^{(m)}\}_{m=1}^{M}$ from the known distribution $p_\mathrm{E}$ and keep them fixed during optimization.

For a receiver with channel $\boldsymbol h$ and noise variance $\sigma_h^2$, define
\begin{equation}
    r(\boldsymbol h,\boldsymbol Q)
    =
    \log_2\left(
        1+
        \frac{|\boldsymbol h\boldsymbol q_\mathrm{s}|^2}
        {\|\boldsymbol h\boldsymbol Q_\mathrm{J}\|_2^2+\sigma_h^2}
    \right).
    \label{eq:slco_rate}
\end{equation}
For $R_0>0$, the outage event is equivalently characterized by a positive secrecy deficit
    $d_m(\boldsymbol Q)
    =
    R_0
    +r_\mathrm{E}^{(m)}
    -r_\mathrm{B},\quad m\in\mathcal{I}_M$
where 
$\mathcal{I}_M = \left\{ {1,2, \ldots ,M} \right\}$,
$r_\mathrm{E}^{(m)}=r(\boldsymbol{h}_\mathrm{E}^{(m)},\boldsymbol Q)$ and $r_\mathrm{B}=r(\boldsymbol{h}_\mathrm{B},\boldsymbol Q)$.
The empirical SOP is
\begin{equation}
    \hat P_{\mathrm{out}}(\boldsymbol Q)
    =
    \frac{1}{M}
    \sum_{m=1}^{M}
    \mathbb {I}\{d_m(\boldsymbol Q)>0\}.
    \label{eq:slco_empirical_sop}
\end{equation}
To obtain a differentiable objective, introduce
\begin{equation}
    \ell_\tau(d)
    =
    \frac{1}{1+\exp(-d/\tau)},
    \quad \tau>0
\end{equation}
and define
\begin{equation}
    F_\tau(\boldsymbol Q)
    =
    \frac{1}{M}
    \sum_{m=1}^{M}
    \ell_\tau\bigl(d_m(\boldsymbol Q)\bigr).
    \label{eq:slco_smooth_sop}
\end{equation}
For each fixed $\tau$, we solve
\begin{subequations}
\label{eq:slco_problem}
\begin{align}
    \underset{\boldsymbol U,\boldsymbol\theta}{\operatorname{minimize}}
    \quad&
    F_\tau\bigl(\boldsymbol B\boldsymbol U\bigr)
    \label{eq:slco_problem_obj}\\
    \operatorname{subject~to}\quad&
    p(\boldsymbol U,\boldsymbol\theta)\le P_{\max}
    \label{eq:slco_problem_power}\\
    &\boldsymbol\theta\in\mathcal X
    \label{eq:slco_problem_box}
\end{align}
\end{subequations}
where $\mathcal{X}=[\theta_{\min},\theta_{\max}]^{{N_\mathrm{S}}\times 1}$.
A decreasing continuation sequence $\tau_1>\tau_2>\cdots>\tau_K>0$ is employed, where each stage is warm-started from the preceding solution. Unlike conservative convex upper bounds that often yield loose approximations, $\ell_\tau(d)$ asymptotically recovers the exact indicator function as $\tau\to 0$ for any continuous secrecy-deficit distribution, while the continuation schedule preserves smooth gradient guidance during early iterations.

\subsubsection{Shared-Load Current Perturbation}

Partition the current matrix as
    $\boldsymbol Q
    =
    \begin{bmatrix}
        \boldsymbol U\\
        \boldsymbol Q_\mathrm{S}
    \end{bmatrix},
    \quad
    \boldsymbol Q_\mathrm{S}
    =
    -\boldsymbol K\boldsymbol Z_\mathrm{SA}\boldsymbol U \in\mathbb C^{N_\mathrm{S}\times L}$.
The passive-port circuit equations give
\begin{equation}
    \big(
        \boldsymbol Z_\mathrm{SS}
        +\jmath\operatorname{diag}(\boldsymbol\theta)
    \big)\boldsymbol Q_\mathrm{S}
    +\boldsymbol Z_\mathrm{SA}\boldsymbol U
    =\boldsymbol 0.
    \label{eq:slco_circuit}
\end{equation}

Let $\Delta\boldsymbol U$ and $\Delta\boldsymbol\theta$ denote joint search directions. Differentiating \eqref{eq:slco_circuit} yields
\begin{equation}
    \Delta\boldsymbol Q
    =
    \boldsymbol B\Delta\boldsymbol U
    +
    \begin{bmatrix}
        \boldsymbol 0_{N_\mathrm{A}\times L}\\
        -\jmath\boldsymbol K
        \operatorname{diag}(\Delta\boldsymbol\theta)
        \boldsymbol Q_\mathrm{S}
    \end{bmatrix}.
    \label{eq:slco_current_direction}
\end{equation}
In particular,
\begin{equation}
    \frac{\partial\boldsymbol Q}{\partial\theta_n}
    =
    \begin{bmatrix}
        \boldsymbol 0_{N_\mathrm{A}\times L}\\
        -\jmath(\boldsymbol K\boldsymbol e_n)
        (\boldsymbol e_n^\mathsf{T}\boldsymbol Q_\mathrm{S})
    \end{bmatrix},\quad n \in \mathcal{I}_{N_\mathrm{S}}
    \label{eq:slco_load_sensitivity}
\end{equation}
where $\boldsymbol e_n$ is the $n$-th canonical basis vector.
Equation~\eqref{eq:slco_load_sensitivity} is an outer-product sensitivity of rank at most one. The vector $\boldsymbol K\boldsymbol e_n$ describes the propagation of a load perturbation through the coupled array, whereas $\boldsymbol e_n^\mathsf{T}\boldsymbol Q_\mathrm{S}$ collects the participation of that scatterer in the confidential and jamming modes. Hence, a single load update simultaneously modifies all the modes according to the same physical circuit.

The corresponding power differential is
\begin{equation}
    \Delta p
    ={}
    2\Re\big\{
    \operatorname{tr}(
        \boldsymbol U^\mathsf{H}\boldsymbol G\Delta\boldsymbol U
    )\big\}
    +
    \operatorname{tr}(
        \boldsymbol U^\mathsf{H}\Delta\boldsymbol G\,\boldsymbol U
    )
    \label{eq:slco_power_direction}
\end{equation}
where
    $\Delta\boldsymbol G
    =
    \Re \left\{
        \jmath\boldsymbol Z_\mathrm{AS}\boldsymbol K
        \operatorname{diag}(\Delta\boldsymbol\theta)
        \boldsymbol K\boldsymbol Z_\mathrm{SA}
    \right\}
    \label{eq:slco_G_direction}$.
The second term in \eqref{eq:slco_power_direction} accounts for the load-dependent input impedance and must be retained.

\subsubsection{Joint Current-Space Descent Direction}

The directional derivative of the smooth objective is
\begin{equation}
    \Delta F_\tau
    =
    \frac{1}{M}
    \sum_{m=1}^{M}
    \omega_m
    \left(
        \Delta r_\mathrm{E}^{(m)}-\Delta r_\mathrm{B}
    \right)
    \label{eq:slco_objective_direction}
\end{equation}
where
\begin{equation}
    \omega_m
    =
    \frac{
        \ell_\tau(d_m)
        \big(1-\ell_\tau(d_m)\big)
    }{\tau},\quad m \in \mathcal{I}_M.
\end{equation}
These weights emphasize samples close to the
secrecy-outage boundary.
The rate differentials can be evaluated analytically.
For a generic receiver, let
    $y_\mathrm{s}=\boldsymbol h\boldsymbol q_\mathrm{s},
    \quad
    \boldsymbol y_\mathrm{J}=\boldsymbol h\boldsymbol Q_\mathrm{J}$
where $\boldsymbol y_\mathrm{J}$ is a row vector, and define
    $a=|y_\mathrm{s}|^2,
    \quad
    D=\|\boldsymbol y_\mathrm{J}\|_2^2+\sigma_h^2$.
Then
\begin{equation}
    \Delta r
    =
    \frac{2}{\ln 2}
    \Re\left\{
        \frac{y_\mathrm{s}^*\Delta y_\mathrm{s}}{D+a}
        -
        \frac{
            a\,\Delta\boldsymbol y_\mathrm{J}\boldsymbol y_\mathrm{J}^\mathsf H
        }{D(D+a)}
    \right\}
    \label{eq:slco_rate_direction}
\end{equation}
with
$\Delta y_\mathrm{s}=\boldsymbol h\Delta\boldsymbol q_\mathrm{s}$
and
$\Delta\boldsymbol y_\mathrm{J}=\boldsymbol h\Delta\boldsymbol Q_\mathrm{J}$.

At each iteration, the joint direction is obtained
by solving
\begin{subequations}
\label{eq:slco_qp}
\begin{align}
    \underset{
        \Delta\boldsymbol U,\Delta\boldsymbol\theta
    }{\operatorname{minimize}}
    \quad&
    \Delta F_\tau
    +\frac{\lambda_\mathrm{Q}}{2}
        \|\Delta\boldsymbol Q\|_\mathrm{F}^2
    +\frac{\lambda_\theta}{2}
        \|\Delta\boldsymbol\theta\|_2^2
    \label{eq:slco_qp_obj}\\
    \operatorname{subject~to}\quad&
    p+\Delta p\le P_{\max}
    \label{eq:slco_qp_power}\\
    &\boldsymbol\theta+\Delta\boldsymbol\theta
        \in\mathcal{X}
    \label{eq:slco_qp_box}
\end{align}
\end{subequations}
where $\lambda_\mathrm{Q}>0$, $\lambda_\theta>0$, and $\Delta\boldsymbol Q$ is given by \eqref{eq:slco_current_direction}.
The quadratic terms regularize the local search by limiting both the induced physical-current variation and the load-control step, thereby preventing excessively large updates for which the first-order circuit model may become inaccurate. In particular, the current-space penalty $\|\Delta\boldsymbol Q\|_\mathrm{F}^2$ directly measures the physical current variation induced by the joint update and thus accounts for the potentially large current response caused by small load perturbations in a strongly coupled DSA. After separating the real and imaginary parts, \eqref{eq:slco_qp} becomes a strictly convex quadratic program.

\subsubsection{Exact Feasibility Restoration}

For a trial step size $t\in(0,1]$, define
    $\boldsymbol\theta_t
    =
    \boldsymbol\theta+t\Delta\boldsymbol\theta,
    \quad
    \tilde{\boldsymbol U}_t
    =
    \boldsymbol U+t\Delta\boldsymbol U$.
Recompute $\boldsymbol B(\boldsymbol\theta_t)$ and
$\boldsymbol G(\boldsymbol\theta_t)$, and evaluate
    $\tilde p_t
    =
    \operatorname{tr}\left(
        \tilde{\boldsymbol U}_t^\mathsf{H}
        \boldsymbol G(\boldsymbol\theta_t)
        \tilde{\boldsymbol U}_t
    \right)$.
Restore power feasibility using
\begin{equation}
    \boldsymbol U_t
    =
    \begin{cases}
        \tilde{\boldsymbol U}_t,
        & \tilde p_t\le P_{\max}\\[1mm]
        \sqrt{\dfrac{P_{\max}}{\tilde p_t}}\,
        \tilde{\boldsymbol U}_t,
        & \tilde p_t>P_{\max}
    \end{cases}.
    \label{eq:slco_retraction}
\end{equation}
The trial current matrix is
    $\boldsymbol Q_t
    =
    \boldsymbol B(\boldsymbol\theta_t)\boldsymbol U_t$.
Starting from $t=1$, backtracking with factor
$\beta\in(0,1)$ is performed until
\begin{equation}
    F_\tau(\boldsymbol Q_t)
    \le
    F_\tau(\boldsymbol Q)
    +ct\,\Delta F_\tau,
    \quad c\in(0,1).
    \label{eq:slco_armijo}
\end{equation}
Trial points outside the valid operating region of the impedance model are rejected.

% Since $\mathcal X$ is convex, the load constraints remain satisfied for $t\in[0,1]$. Equation~\eqref{eq:slco_retraction} guarantees the original power constraint, while $\boldsymbol Q_t=\boldsymbol B(\boldsymbol\theta_t)\boldsymbol U_t$ enforces the exact shared-load circuit relation. Full-power transmission is not imposed.

\begin{algorithm}[t]
\caption{Shared-Load Current-Space Optimization}
\label{alg:slco}
\textbf{Input:}
$\boldsymbol Z$, $\boldsymbol h_\mathrm{B}$, $p_\mathrm{E}$, $R_0$,
$P_{\max}$, $\mathcal X$;
$\{\tau_k\}_{k=1}^{K}$;
$\lambda_Q,\lambda_\theta$;
$c,\beta$;
$\epsilon$, $I_{\max}$;\\
\textbf{Initialize:}
$\boldsymbol\theta$, $\boldsymbol U$, and the feasible set $\mathcal C\gets\varnothing$;\\
\begin{algorithmic}[1]
\State Draw fixed training samples from $p_\mathrm{E}$ and generate independent test samples;

\For{each feasible initialization}
    \State Add $(\boldsymbol U,\boldsymbol\theta)$ to $\mathcal C$;

    \For{$k=1,\ldots,K$}
        \State Set $\tau\gets\tau_k$;

        \For{$i=1,\ldots,I_{\max}$}
            \State Compute 
            $\boldsymbol K$, $\boldsymbol B$, $\boldsymbol G$,
            $\boldsymbol Q$, and $p$;

            \State Evaluate $F_\tau(\boldsymbol Q)$ and construct
            the differentials in
            \eqref{eq:slco_current_direction}--%
            \eqref{eq:slco_rate_direction};

            \State Solve \eqref{eq:slco_qp} for
            $(\Delta\boldsymbol U,\Delta\boldsymbol\theta)$;

            \If{$
            \lambda_\mathrm{Q}\|\Delta\boldsymbol Q\|_\mathrm{F}^2
            +\lambda_\theta\|\Delta\boldsymbol\theta\|_2^2
            \le \epsilon^2
            $}
                \State \textbf{break}
            \EndIf

            \State Perform backtracking line search using
            \eqref{eq:slco_retraction} and
            \eqref{eq:slco_armijo} to obtain a feasible
            $(\boldsymbol U_t,\boldsymbol\theta_t)$;

            \State Update
            $(\boldsymbol U,\boldsymbol\theta)
            \gets
            (\boldsymbol U_t,\boldsymbol\theta_t)$
            and add it to $\mathcal C$;
        \EndFor
    \EndFor
\EndFor

\State Select $(\boldsymbol U^\star,\boldsymbol\theta^\star)$
from $\mathcal C$ with the smallest training
$\hat P_{\mathrm{out}}$;
\State Recover
$\boldsymbol W_\mathrm{D}^\star
=\jmath\,2\sqrt R\,
\boldsymbol G^{1/2}(\boldsymbol\theta^\star)\boldsymbol U^\star$;
\State Evaluate the SOP using the independent test samples;
\end{algorithmic}
\textbf{Output:} 
$\boldsymbol\theta^\star$ and $\boldsymbol W_\mathrm{D}^\star$.
\end{algorithm}

\subsubsection{Algorithm and Descent Property}

For fixed training samples and fixed $\tau$, the zero direction is feasible for \eqref{eq:slco_qp}. Therefore, its optimal solution satisfies
\begin{equation}
    \Delta F_\tau
    \le
    -\frac{\lambda_Q}{2}\|\Delta\boldsymbol Q\|_\mathrm{F}^2
    -\frac{\lambda_\theta}{2}
        \|\Delta\boldsymbol\theta\|_2^2.
    \label{eq:slco_descent}
\end{equation}
Any nonzero optimal direction is consequently a descent direction for the smooth objective.
Together with \eqref{eq:slco_armijo}, this ensures that the accepted objective values are nonincreasing within each smoothing stage. Since $F_\tau\ge0$, the objective-value sequence converges. 

The complete procedure is summarized in Algorithm~\ref{alg:slco}. Multiple feasible initializations may be used to reduce sensitivity to local solutions and sigmoid saturation. Final candidate selection uses the unsmoothed training SOP, whereas independent test samples are reserved for performance evaluation.

\begin{figure*}[t]
\centering
\includegraphics[width=16cm]{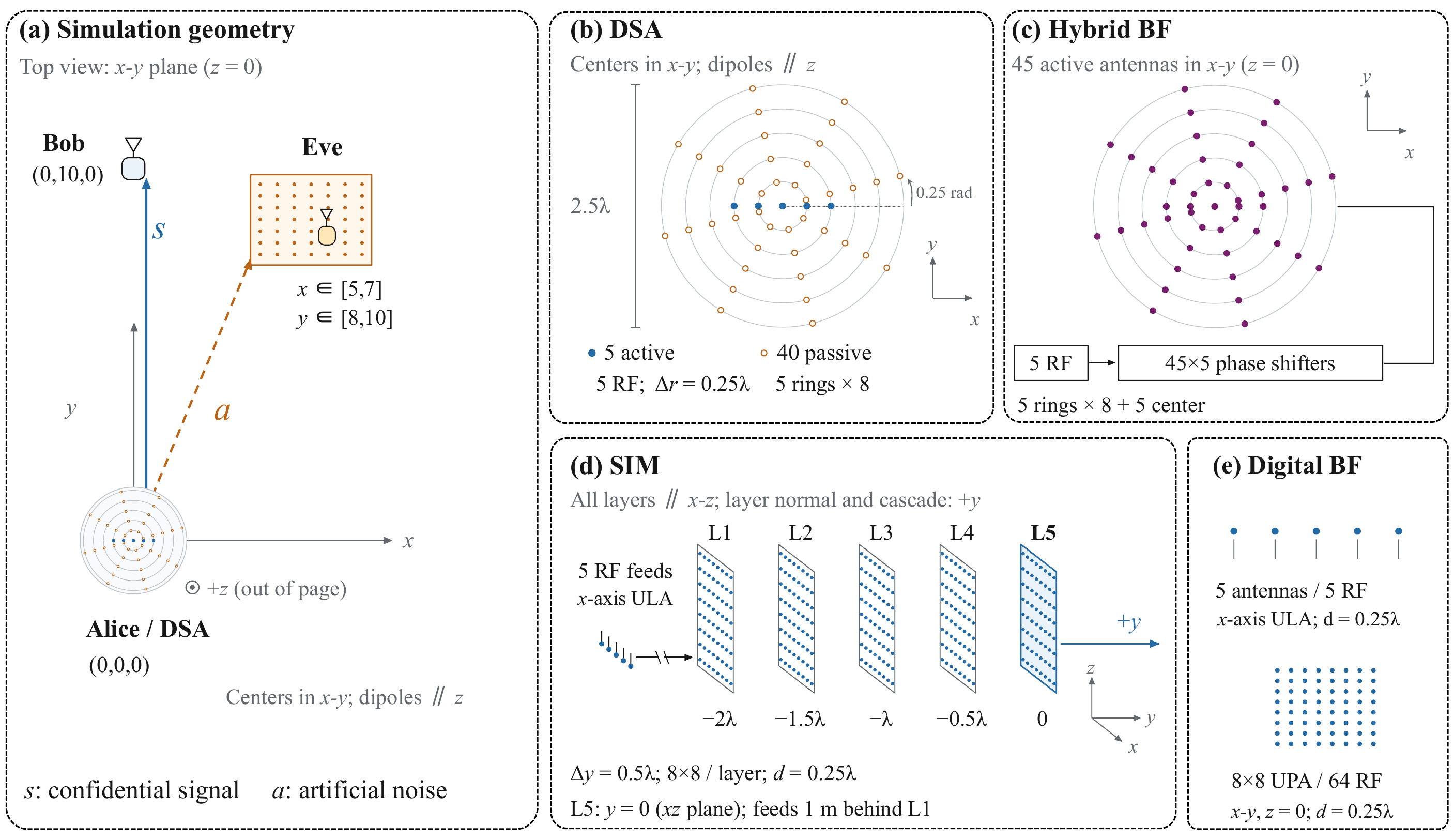}
\caption{Simulation geometry and transceiver architectures: (a) node locations and potential Eve region in the $x$-$y$ plane; (b) proposed DSA; (c) hybrid BF baseline; (d) SIM baseline; and (e) fully digital BF baselines.}
\label{SimulationFigure}
\end{figure*}

\section{Numerical Results}

In this section, we numerically evaluate the proposed DSA-enabled secure transmission framework under the two Eve-CSI assumptions considered in Sections~IV and~V. The two cases share the same DSA hardware configuration, transmit-power budget, and Bob geometry, whereas the Eve-channel model and the corresponding design parameters are specified separately for each case.

\subsection{DSA Simulation Settings}

\subsubsection{DSA Hardware Configuration}

We consider a narrowband DSA operating at $f_\mathrm{c}=2.4$~GHz with $R=50~\Omega$ and vertically polarized half-wavelength dipoles. 
The DSA consists of $N_\mathrm A = 5$ active elements symmetrically arranged along the $x$-axis with a spacing of $0.25\lambda$, and $N_\mathrm S = 40$ passive scatterers arranged over $5$ concentric rings with a radial spacing of $\Delta r = 0.25\lambda$ (resulting in a maximum aperture of $2.5\lambda$), where the eight scatterers on each ring are uniformly distributed with an azimuthal offset of $\phi_0 = 0.25$~rad to avoid overlapping with the $x$-axis active ports.
Matrix $\boldsymbol{Z}$ is computed analytically using the coupling model in\cite{balanis2016antenna}. The passive loads are purely reactive and constrained to $\theta_n\in[-300,300]~\Omega$.

\subsubsection{Deployment Geometry, Channel Model, and SNR}

Unless otherwise specified, $N_\mathrm{J}=4$ AN streams are employed, the transmit-power budget is $P_{\max}=1$~W. 
Bob is located at $(0,10,0)$~m.
The possible Eve region is $\Omega_\mathrm E=[5,7]\times[8,10]$ m$^2$.
An LoS-dominated Rician propagation model with a Rician $\kappa$-factor of $10$~dB is adopted. 
Following the transimpedance channel representation in~\cite{Dar:J26}, the deterministic LoS response between the $n$-th DSA element located at $\boldsymbol{p}_n$ and a receiver located at $\boldsymbol{r}$ is modeled as 
$ \bar{h}_n(\boldsymbol{r}) = \jmath\frac{\eta c}{4\pi^2 f_\mathrm{c} d_n} F_{\rm t}(\vartheta_n) F_{\rm r}(\vartheta_n) \exp\left(-\jmath 2\pi \frac{f_\mathrm{c}}{c} d_n\right)$
where $c$ represents the propagation speed of EM waves in vacuum, $d_n=\left\|\boldsymbol{r}-\boldsymbol{p}_n\right\|_2$,  $\eta$ is the free-space wave impedance, $F_{\rm t}(\vartheta_n)$ and $F_{\rm r}(\vartheta_n)$ denote the transmit and receive pattern factors of the half-wavelength dipoles, respectively. For the considered vertically polarized half-wavelength dipoles and coplanar geometry, the corresponding pattern factors reduce to $F_{\rm t}(\vartheta_n)=F_{\rm r}(\vartheta_n)=1$.
The instantaneous channel is then generated as
$\boldsymbol{h}(\boldsymbol{r})
=
\sqrt{\frac{\kappa}{\kappa+1}}\,
\bar{\boldsymbol{h}}(\boldsymbol{r})
+
\sqrt{\frac{1}{\kappa+1}}\,
\boldsymbol{g}
\operatorname{diag}
\left(
\left|
\bar{\boldsymbol{h}}(\boldsymbol{r})
\right|
\right)
$
where $\kappa=10$ and $\boldsymbol{g}\in\mathbb{C}^{1\times N} \sim\mathcal{CN}\left(\boldsymbol{0},\boldsymbol{I}_N\right)$.
For Eve in the statistical-CSI case, the position $\boldsymbol{r}$ is also random and is drawn uniformly from the prescribed eavesdropping region.
The SNR reported in the following figures is a normalized reference SNR, defined as $\mathrm{SNR}=10\log_{10}\left(\frac{\bar{P}_{\max}}{\sigma^2}\right)$, where $\bar{P}_{\max}\triangleq\beta_{\mathrm{ref}}P_{\max}$ denotes the effective reference power incorporating the common reference channel power gain $\beta_{\mathrm{ref}}$ accounting for path loss, and $\sigma^2$ denotes the noise variance.

\subsubsection{Case 1 Settings}

\label{sec:numerical-case1-settings}

For Case~1, the synthesis weight is set to $\mu=0.7$, while the target confidential-signal and jamming responses are specified by $\alpha_\mathrm{B}=3\sqrt{P_{\max}}$ and $\rho_\mathrm{J}=0.3\alpha_\mathrm{B}^2$, respectively. 
The possible Eve region is discretized into a $7\times7$ training grid, while $500$ independently generated locations are used for testing

\subsubsection{Case 2 Settings}

For Case~2, Eve's instantaneous CSI is unavailable and only its channel distribution is exploited. For each realization, Eve's position is drawn uniformly from $\Omega_{\mathrm{E}}$ with an independent Rician small-scale fading realization. Unless otherwise specified, the SLCO algorithm is executed using $M=250$ training realizations, and the resulting SOP is evaluated over $M_{\mathrm{test}}=5000$ independent test realizations. The  continuation sequence is set to $\tau\in\{0.30,0.15,0.07,0.03\}$, regularization weights $\lambda_\mathrm{Q}=1$ and $\lambda_\theta=10^{-4}$.

The simulation geometry and considered transceiver architectures are illustrated in Fig.~\ref{SimulationFigure}.

\subsection{Baseline Configurations}
\label{subsec:baseline_designs}

This subsection summarizes the hardware configurations and design criteria of the hybrid BF, SIM-assisted, and fully digital BF baselines.

\subsubsection{Hybrid Beamforming}
\label{subsubsec:bl_hbf}
The hybrid BF baseline adapts the AN-aided architecture in~\cite{mao2025joint} to the considered single-Bob, narrowband setting. It uses $45$ active antennas on the DSA-related footprint and five RF chains connected through a $45\times5$ constant-modulus phase-shifter network, carrying one confidential stream and $4$ AN streams. The RF matrix is constructed from Bob's channel and Eve training data and then fixed; the digital block uses response synthesis in Case~1 and smooth sample-based SOP minimization in Case~2. This provides a conventional hybrid reference with the same RF-chain budget and a comparable array footprint.

\subsubsection{SIM-Assisted Transmission with AN}
\label{subsubsec:bl_sim}
The SIM baseline adapts the cascaded phase-only architecture in~\cite{kavianinia2025secrecy}, using five RF-fed antennas and five $8\times8$ metasurface layers with intra-layer spacing $0.25\lambda$ and layer spacing $0.5\lambda$.
It carries one confidential stream and $4$ Bob-null AN streams. Its transverse diagonal aperture, approximately $2.47\lambda$, is close to the DSA diameter of $2.5\lambda$, while its $320$ phase controls constitute a different passive-hardware configuration. Digital coefficients and layer phases are designed using the worst-location secrecy rate in Case~1 and smooth sample-based SOP minimization in Case~2. Thus, the comparison matches the RF-chain count and approximate transverse aperture while retaining the distinct propagation models.

\subsubsection{Fully Digital Beamforming}
The fully digital BF references use a five-element ULA with five RF chains and an $8\times8$ UPA with $64$ RF chains, both with $0.25\lambda$ spacing and one RF chain per antenna.
Both use impedance-based power normalization and the case-specific digital synthesis or SOP solver. The $5$-RF-chain array matches the DSA's RF-chain budget, whereas the $64$-RF-chain array provides an approximately aperture-matched reference at a higher RF-chain cost. Both transmit $4$ AN streams in Case~1. In Case~2, their AN blocks allow $4$ and $63$ streams, respectively, reflecting their different available digital dimensions.

\begin{figure}[t]
\centering
\includegraphics[width=7.5cm]{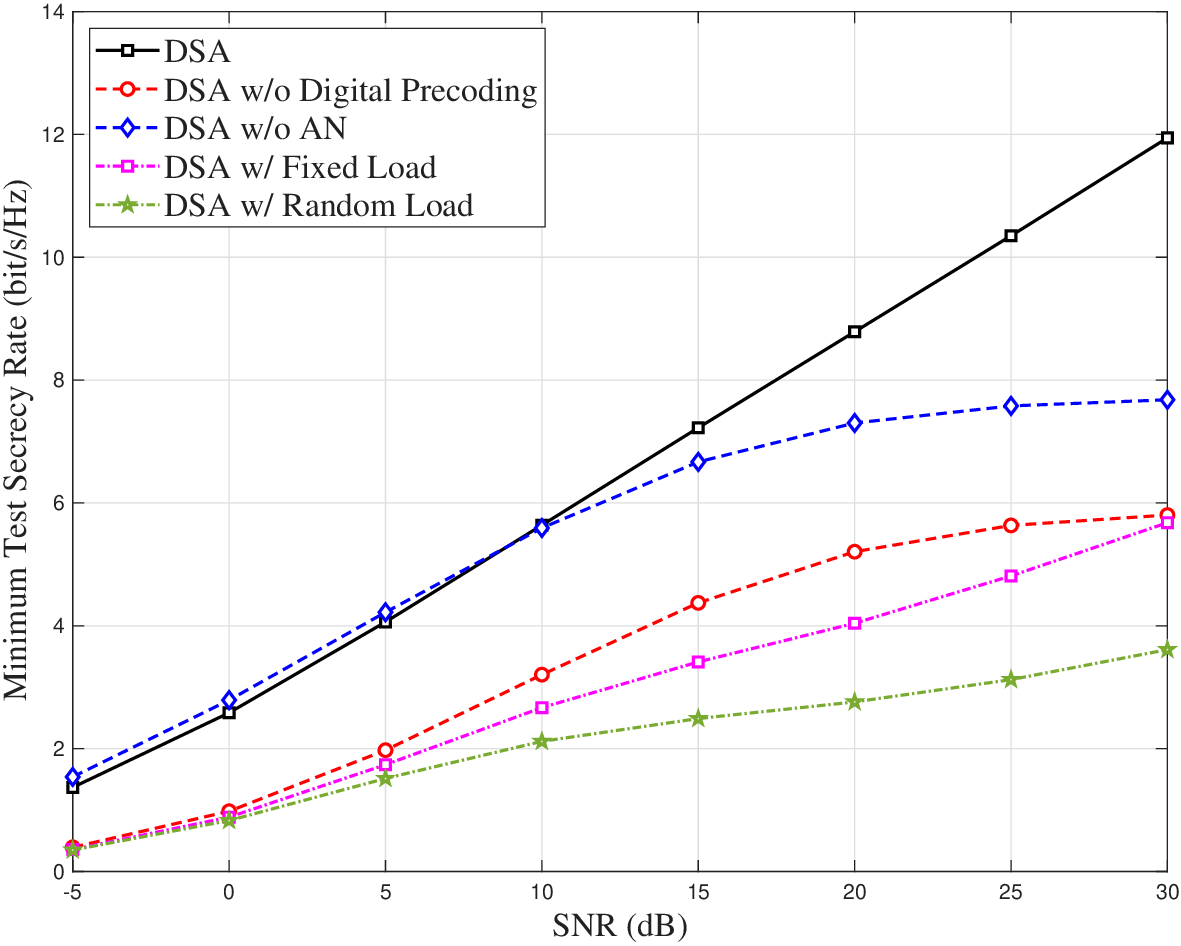}
\caption{Minimum test secrecy rate versus SNR for the proposed DSA-enabled secure transmission scheme and its design variants in Case~1.}
\label{Result1}
\end{figure}

\subsection{Simulation Analysis}

\subsubsection{Case 1: Regional Secrecy Performance}

We first evaluate the regional secrecy performance of the proposed DSA-enabled design under different SNR levels. 
For comparison, we consider four schemes: without digital precoding, where the streams are directly mapped to the RF chains and only the DSA loads are optimized; without AN, where only the confidential-signal mode is retained; fixed load, where $\boldsymbol{\theta}=\boldsymbol{0}$; random load, where $\boldsymbol{\theta}$ is fixed to a randomly generated feasible configuration.
Fig.~\ref{Result1} reports the minimum secrecy rate over the test locations as a function of SNR. The proposed joint digital/EM design achieves the best overall secrecy performance among the considered schemes, with its advantage becoming increasingly pronounced as the SNR increases. At $30$~dB, the proposed DSA achieves approximately $11.9$~bit/s/Hz, whereas all four considered schemes exhibit substantially lower minimum secrecy rates. Removing AN causes the secrecy rate to saturate at high SNR, confirming that spatial jamming becomes increasingly important as receiver noise diminishes. In addition, removing digital precoding or fixing/randomizing the passive loads causes substantial performance degradation. These results demonstrate that the security gain stems from jointly exploiting digital excitation, AN, and the reconfigurable EM-domain DoF provided by the DSA.

\begin{figure}[t]
\centering
\includegraphics[width=7.5cm]{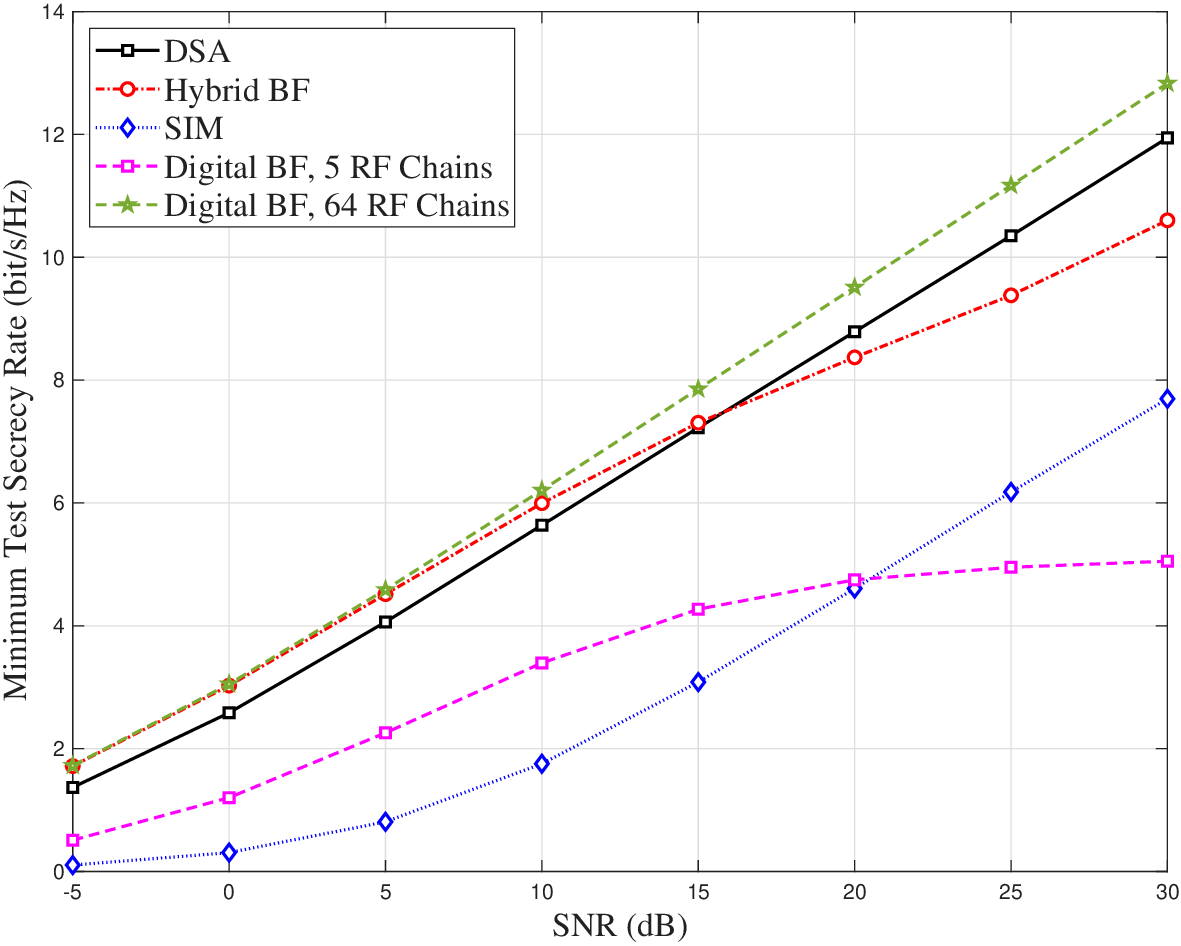}
\caption{Minimum test secrecy rate versus SNR for the proposed DSA and the hybrid beamforming, SIM, and digital beamforming baselines in Case 1.}
\label{Result2}
\end{figure}

We further compare the proposed DSA-enabled secure transmission scheme with several baseline architectures. 
As shown in Fig.~\ref{Result2}, the hybrid BF performs relatively close to the DSA at low and moderate SNR, but the DSA exhibits a clear advantage at high SNR, indicating that the load-dependent mutual-coupling mechanism provides more effective leakage suppression and AN shaping than the constant-modulus analog mapping of hybrid BF. 
The DSA--SIM comparison is approximately matched in both RF-chain count and physical aperture. The higher secrecy rate achieved by the DSA, particularly at medium and high SNR, shows the benefit of directly shaping coupled current distributions through reconfigurable mutual coupling over cascaded phase-only wave-domain processing. 
We also include a fully digital BF baseline with $5$ RF chains. Although it has the same number of RF chains as the DSA, it lacks both the enlarged radiating aperture and the reconfigurable passive-scattering DoF, leading to a substantially lower secrecy rate and earlier saturation at high SNR. 
The fully digital BF baseline with $64$ RF chains achieves the highest secrecy rate at medium and high SNR. Nevertheless, the proposed DSA remains close to it while using only $5$ RF chains. At $30$~dB, the DSA achieves approximately $11.9$~bit/s/Hz compared with approximately $12.8$~bit/s/Hz for the $64$-RF-chain fully digital array. 
Overall, under matched RF-chain budgets and physical apertures, these comparisons confirm that the secrecy gain of the proposed DSA stems from its rich reconfigurable EM-domain DoF enabled by strong reactive mutual coupling.

\begin{figure}[t]
\centering
\includegraphics[width=7.5cm]{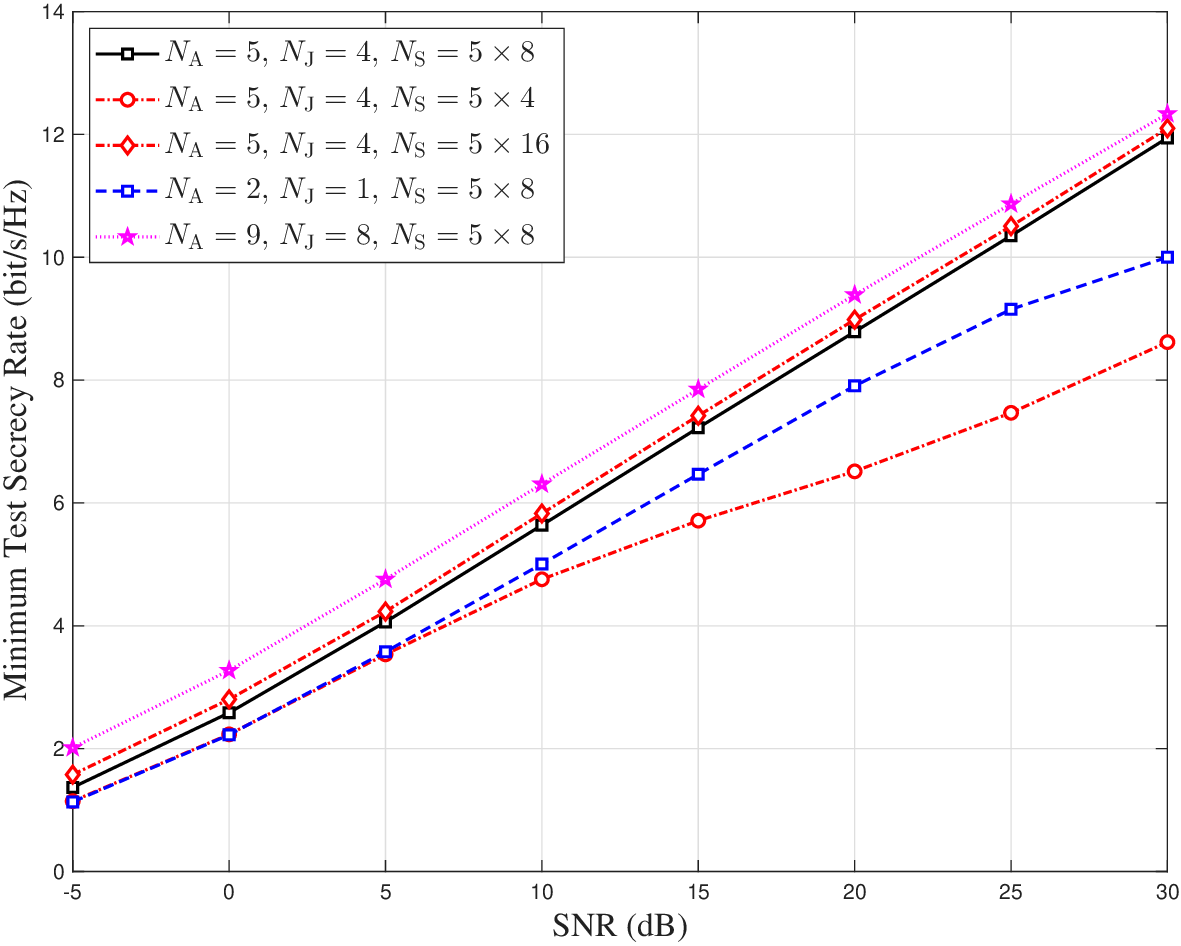}
\caption{Minimum test secrecy rate versus SNR for the proposed DSA-enabled secure transmission scheme with different $N_\mathrm{A}$, $N_\mathrm{J}$, and $N_\mathrm S$ in Case 1. In the legend, $N_\mathrm S$ is expressed as the number of concentric rings times the number of passive scatterers per ring.}
\label{Result3}
\end{figure}

Fig.~\ref{Result3} investigates the impact of the DSA configuration on the minimum test secrecy rate. For fixed $N_\mathrm{A}=5$ and $N_\mathrm{J}=4$,
increasing $N_\mathrm S$ from $20$ to $40$ yields a substantial secrecy improvement, whereas further increasing $N_\mathrm S$ to $80$ provides only a marginal gain. This indicates diminishing returns from additional passive scatterers as the available EM-domain degrees of freedom become sufficient for confidential-signal shaping and spatial jamming. With $N_\mathrm S=40$, increasing $(N_\mathrm{A},N_\mathrm{J})$ from $(2,1)$ to $(5,4)$ significantly enhances secrecy performance, while a further increase to $(9,8)$ offers a relatively modest improvement. These results demonstrate that the proposed DSA can achieve favorable secrecy performance with a moderate number of RF chains and reconfigurable scatterers, highlighting its potential for hardware-efficient secure transmission.

\subsubsection{Case 2: Secrecy Outage Performance}

\begin{figure}[t]
\centering
\includegraphics[width=7.5cm]{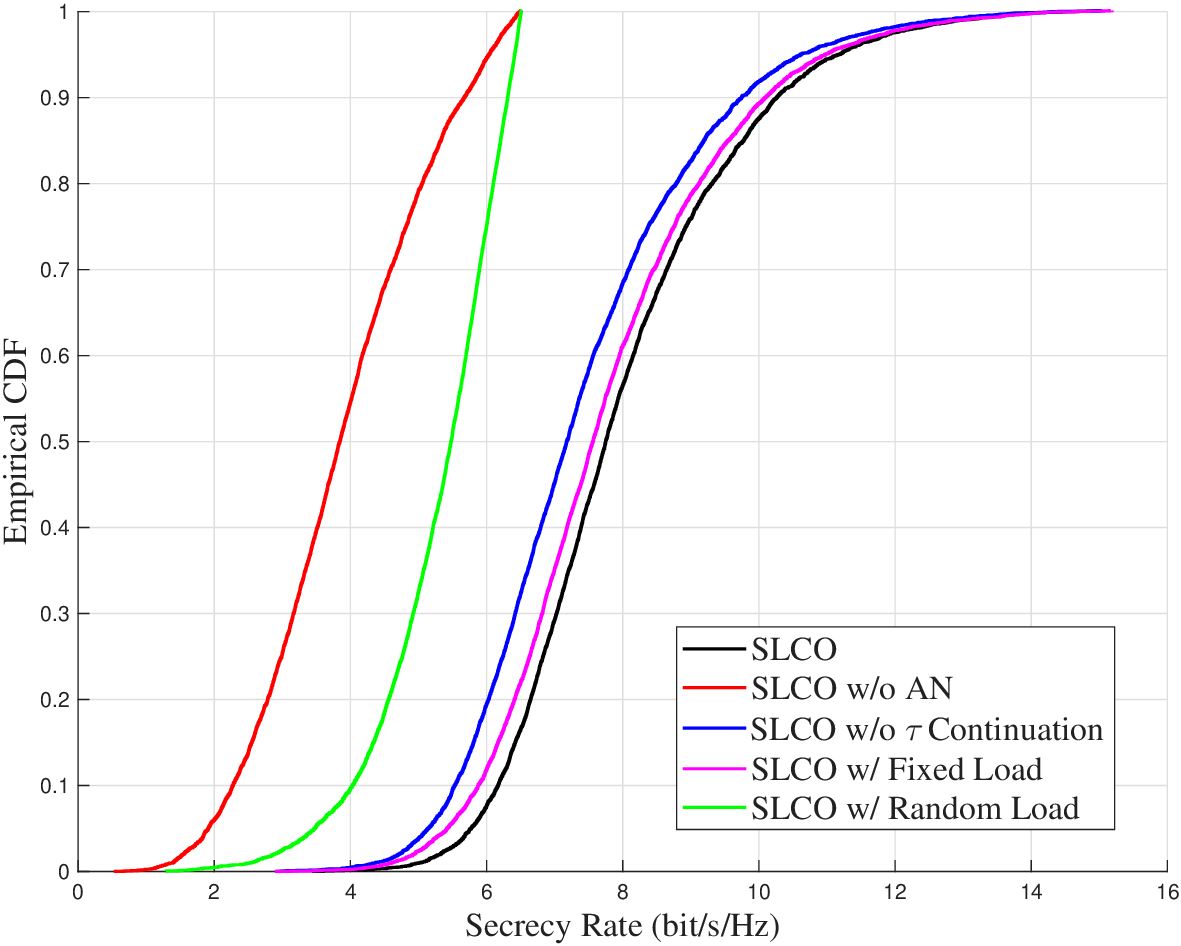}
\caption{Empirical CDF of the secrecy rate with statistical CSI of Eve for the proposed SLCO scheme and its design variants in Case 2 at SNR = 15 dB.}
\label{Result4}
\end{figure}

Fig.~\ref{Result4} shows the empirical CDF of the secrecy rate evaluated over the independent test channel realizations. 
The proposed joint design yields the most favorable secrecy-rate distribution, with its CDF shifted toward higher secrecy rates relative to the other considered schemes. In particular, removing AN results in a pronounced degradation, demonstrating that statistical channel knowledge alone is insufficient to suppress unfavorable Eve realizations through confidential-signal shaping. Fixing or randomly selecting the passive loads also degrades the secrecy-rate distribution, which confirms that the reconfigurable EM-domain DoF provided by the passive scatterers remain important even when Eve's instantaneous channel is unavailable. Moreover, directly optimizing with a single small smoothing parameter leads to a performance loss compared with the continuation strategy, indicating that gradual reduction of $\tau$ improves the numerical robustness of the sample-based SOP optimization.

\begin{figure}[t]
\centering
\includegraphics[width=7.5cm]{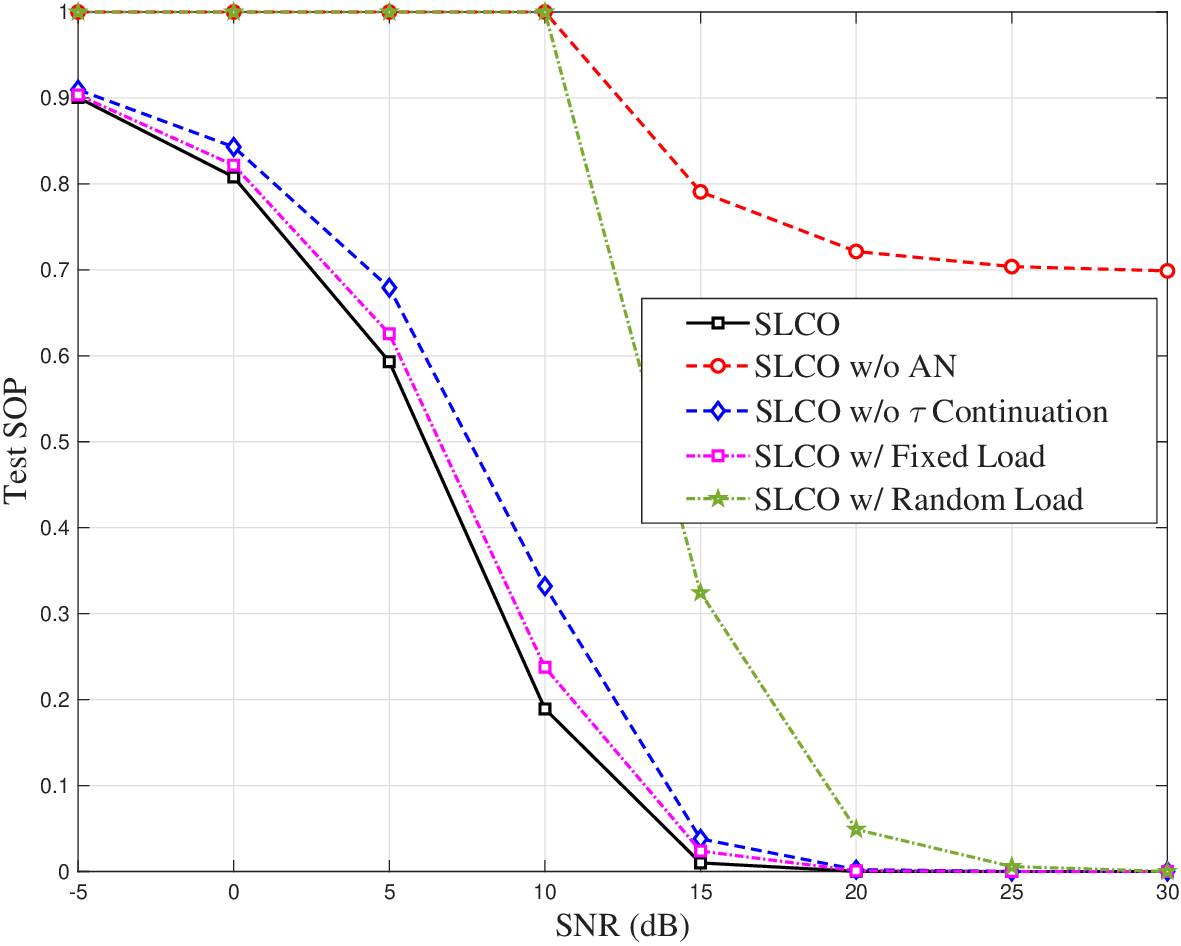}
\caption{Test secrecy outage probability versus SNR with statistical CSI of Eve for the proposed SLCO scheme and its design variants when $R_0=5$ bit/s/Hz in Case 2. }
\label{Result5}
\end{figure}

\begin{figure}[t]
\centering
\vspace{5pt}
\includegraphics[width=7.5cm]{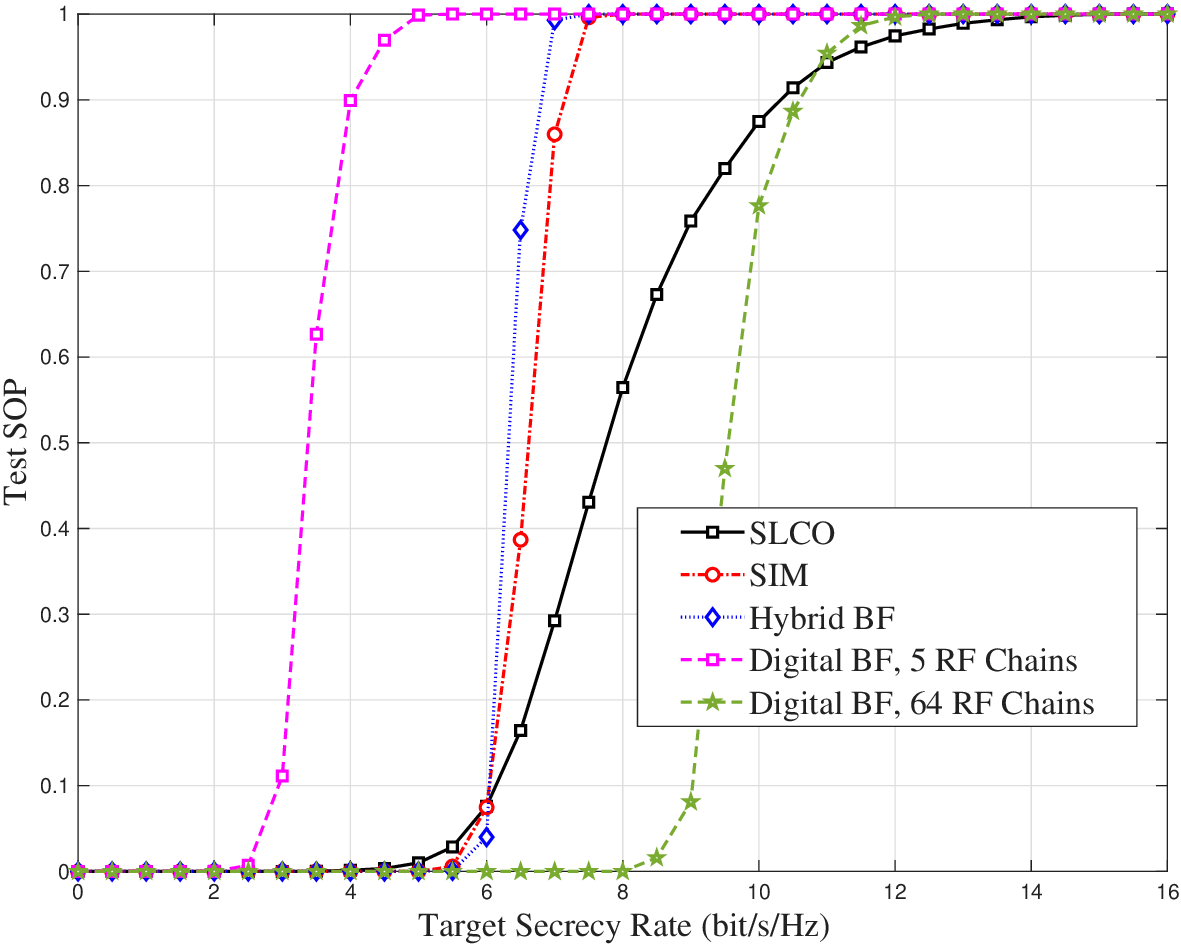}
\caption{Test secrecy outage probability versus target secrecy rate $R_0$ for the proposed SLCO scheme and the SIM, hybrid BF, and fully digital BF baselines in Case 2 at SNR = 15 dB.}
\label{Result6}
\end{figure}

We further evaluate the sensitivity of the obtained designs to the receiver SNR in Fig.~\ref{Result5}. As the SNR increases, the SOP of the proposed SLCO scheme decreases rapidly, whereas the scheme without AN exhibits a clear outage floor. This behavior is consistent with the interference-limited nature of secure transmission at high SNR: when thermal noise becomes weak, intentionally generated AN provides an effective mechanism for limiting Eve's achievable rate over random channel realizations. 
The fixed-load and random-load variants also exhibit higher SOP over a substantial SNR range, demonstrating that jointly adapting the DSA loads and current excitations improves robustness against the uncertainty of Eve's channel.

Fig.~\ref{Result6} shows the test SOP as a function of the target secrecy rate $R_0$ at an SNR of $15$~dB. Each transmission design is held fixed throughout the threshold sweep. The $5$-RF-chain fully digital BF baseline exhibits the earliest outage transition, and the SOPs of hybrid BF and SIM rise sharply between approximately $6$ and $7.5$~bit/s/Hz. With $5$ RF chains and $40$ reconfigurable passive scatterers, SLCO exhibits a more gradual increase and achieves a lower test SOP than all three $5$-RF-chain baselines at the plotted target rates from $7$ to $9$~bit/s/Hz. The $64$-RF-chain fully digital BF baseline sustains lower outage probabilities at higher target rates, remaining below SLCO through $R_0=10.5$~bit/s/Hz. The two curves cross near $11$~bit/s/Hz, where both SOPs exceed $0.9$.

% In Fig.~\ref{Result6}, we compare the test SOP of the proposed SLCO scheme with representative SIM, hybrid BF, and fully digital BF baselines versus the target secrecy rate $R_0$ at an SNR of $15$ dB. 
% The transmission designs are kept fixed, and $R_0$ is varied only as the outage threshold during evaluation.
% The SOP of all schemes increases with $R_0$, reflecting the tradeoff between secrecy rate and transmission reliability. The $5$-RF-chain fully digital BF baseline exhibits the earliest outage transition, whereas hybrid BF and SIM benefit from additional spatial processing DoF. Despite minor performance differences at lower target rates, SLCO achieves a more favorable SOP--secrecy-rate tradeoff as $R_0$ increases. At $R_0=6.5$ bit/s/Hz, its SOP is approximately $0.16$, substantially lower than those of SIM and hybrid BF. This advantage stems from the DSA's reconfigurable EM-domain DoF: joint optimization of digital excitations and shared passive loads exploits mutual coupling to shape confidential and AN radiation modes, enhancing Bob's signal while mitigating leakage under statistical Eve CSI. Although the $64$-RF-chain fully digital BF benchmark achieves the lowest SOP through more independently controlled spatial DoF, the DSA outperforms the considered $5$-RF-chain baselines at higher target rates using only $5$ RF chains and $40$ reconfigurable passive scatterers. These results demonstrate a favorable tradeoff between secrecy performance and complexity without requiring instantaneous Eve CSI.

% 

\section{Conclusion}

In this paper, we investigated physical-layer security in DSA-enabled wireless systems by exploiting the reconfigurable EM-domain DoF enabled by strong mutual coupling between active elements and passive scatterers. A multifunctional secure transmission framework was developed to jointly synthesize confidential and artificial-noise modes through the joint design of digital excitations and a shared DSA load configuration. For location-dependent Eve CSI, we formulated a security-oriented EM synthesis problem, established explicit connections between the synthesis errors and the legitimate/eavesdropping SINRs and secrecy rate, and developed an alternating-optimization algorithm. For statistical Eve CSI, we formulated secrecy-outage-probability minimization and proposed a shared-load current-space optimization method that jointly optimizes the current excitations and tunable loads. 
Numerical results demonstrate the secrecy benefits of jointly optimizing digital excitations, AN, and reconfigurable loads. The proposed DSA achieves superior secrecy performance over representative beamforming and SIM-based benchmarks with the same number of RF chains in the considered operating regimes, while offering competitive performance with substantially fewer RF chains than the $64$-RF-chain fully digital benchmark. These results highlight the potential of DSAs for   
multifunctional secure EM transmission with reduced RF-chain-related hardware complexity.

\appendices

\section{Proof of Lemma 1}

From the definition of $\mathcal{E}_\mathrm{s}$ in \eqref{SignalError}, we have
\begin{equation}
\left|
    \boldsymbol{h}_\mathrm{B}\boldsymbol{q}_\mathrm{s}(\boldsymbol{\theta})-\alpha_\mathrm{B}
\right|^2
\le
\mathcal{E}_\mathrm{s}.
\end{equation}
Since $\alpha_\mathrm{B}>0$, the reverse triangle inequality yields
\begin{equation}
\left|
    \boldsymbol{h}_\mathrm{B}\boldsymbol{q}_\mathrm{s}(\boldsymbol{\theta})
\right|
\ge
\left[
    \alpha_\mathrm{B}-\sqrt{\mathcal{E}_\mathrm{s}}
\right]_+.
\label{eq:bob_signal_bound}
\end{equation}
Similarly, from the first term of $\mathcal{E}_\mathrm{J}$ in \eqref{JammingError}, we have
\begin{equation}
\left\|
    \boldsymbol{h}_\mathrm{B}\boldsymbol{Q}_\mathrm{J}(\boldsymbol{\theta})
\right\|_2^2
\le
N_\mathrm{J}\mathcal{E}_\mathrm{J}.
\label{eq:bob_jamming_bound}
\end{equation}
Substituting \eqref{eq:bob_signal_bound} and
\eqref{eq:bob_jamming_bound} into \eqref{eq:gammaB_case1} gives
\eqref{eq:gammaB_lower_bound}.

For the $t$-th eavesdropping test point, the second term of $\mathcal{E}_\mathrm{s}$ gives
\begin{equation}
\left|
    \boldsymbol{h}_{\mathrm{E},t}\boldsymbol{q}_\mathrm{s}(\boldsymbol{\theta})
\right|^2
\le
\left\|
    \boldsymbol{H}_\mathrm{E}\boldsymbol{q}_\mathrm{s}(\boldsymbol{\theta})
\right\|_2^2
\le
T_\mathrm{E}\mathcal{E}_\mathrm{s},\quad t\in \mathcal{I}_{T_\mathrm{E}}.
\label{eq:eve_signal_bound}
\end{equation}
Furthermore, from the definition of $\mathcal{E}_\mathrm{J}$,
\begin{equation}
\left\|
    \boldsymbol{H}_\mathrm{E}\boldsymbol{Q}_\mathrm{J}(\boldsymbol{\theta})
    -
    \boldsymbol{J}_\mathrm{E}
\right\|_\mathrm{F}^2
\le
T_\mathrm{E} N_\mathrm{J}\mathcal{E}_\mathrm{J}.
\end{equation}
Therefore, for each row,
\begin{equation}
\left\|
    \boldsymbol{h}_{\mathrm{E},t}\boldsymbol{Q}_\mathrm{J}(\boldsymbol{\theta})
    -
    [\boldsymbol{J}_\mathrm{E}]_{t,:}
\right\|_2
\le
\sqrt{T_\mathrm{E} N_\mathrm{J}\mathcal{E}_\mathrm{J}},\quad t\in \mathcal{I}_{T_\mathrm{E}}.
\end{equation}
Using the reverse triangle inequality together with
$\|[\boldsymbol{J}_\mathrm{E}]_{t,:}\|_2=\sqrt{\rho_\mathrm{J}}$ yields
\begin{equation}
\left\|
    \boldsymbol{h}_{\mathrm{E},t}\boldsymbol{Q}_\mathrm{J}(\boldsymbol{\theta})
\right\|_2
\ge
\left[
    \sqrt{\rho_\mathrm{J}}
    -
    \sqrt{T_\mathrm{E} N_\mathrm{J}\mathcal{E}_\mathrm{J}}
\right]_+,\quad t\in \mathcal{I}_{T_\mathrm{E}}.
\label{eq:eve_jamming_bound}
\end{equation}
Combining \eqref{eq:eve_signal_bound} and
\eqref{eq:eve_jamming_bound} with \eqref{eq:gammaEt_case1}
establishes \eqref{eq:gammaE_upper_bound}.

\section{Proof of Lemma 2}

Introducing a Lagrange multiplier $\lambda\geq 0$ associated with the
transmit-power constraint, the Lagrangian of the problem in \eqref{P2} is
\begin{align}
\mathcal{L}
=&\,
\mu
\left\|\boldsymbol{A}\boldsymbol{w}_\mathrm{s}-\boldsymbol{b}_\mathrm{s}\right\|_2^2
+
\frac{1-\mu}{N_\mathrm{J}}
\left\|\boldsymbol{A}\boldsymbol{W}_\mathrm{J}-\boldsymbol{B}_\mathrm{J}\right\|_\mathrm{F}^2
\nonumber\\
&+
\lambda
\left(
\left\|\boldsymbol{w}_\mathrm{s}\right\|_2^2
+
\left\|\boldsymbol{W}_\mathrm{J}\right\|_\mathrm{F}^2
-
4RP_{\max}
\right).
\label{eq:app_lagrangian}
\end{align}
Then, we have
\begin{align}
\frac{\partial
\left\|\boldsymbol{A}\boldsymbol{w}_\mathrm{s}-\boldsymbol{b}_\mathrm{s}\right\|_2^2}
{\partial \boldsymbol{w}_\mathrm{s}^{*}}
&=
\boldsymbol{A}^\mathsf{H}
\left(\boldsymbol{A}\boldsymbol{w}_\mathrm{s}-\boldsymbol{b}_\mathrm{s}\right)
\label{eq:app_derivative_ws1}
\\
\frac{\partial
\left\|\boldsymbol{w}_\mathrm{s}\right\|_2^2}
{\partial \boldsymbol{w}_\mathrm{s}^{*}}
&=
\boldsymbol{w}_\mathrm{s}
\label{eq:app_derivative_ws2}
\\
\frac{\partial
\left\|\boldsymbol{A}\boldsymbol{W}_\mathrm{J}-\boldsymbol{B}_\mathrm{J}\right\|_\mathrm{F}^2}
{\partial \boldsymbol{W}_\mathrm{J}^{*}}
&=
\boldsymbol{A}^\mathsf{H}
\left(\boldsymbol{A}\boldsymbol{W}_\mathrm{J}-\boldsymbol{B}_\mathrm{J}\right)
\label{eq:app_derivative_WJ1}
\\
\frac{\partial
\left\|\boldsymbol{W}_\mathrm{J}\right\|_\mathrm{F}^2}
{\partial \boldsymbol{W}_\mathrm{J}^{*}}
&=
\boldsymbol{W}_\mathrm{J}.
\label{eq:app_derivative_WJ2}
\end{align}

The KKT stationarity condition with respect to $\boldsymbol{w}_\mathrm{s}^{*}$
therefore gives
\begin{align}
\frac{\partial\mathcal{L}}
{\partial\boldsymbol{w}_\mathrm{s}^{*}}
&=
\mu\boldsymbol{A}^\mathsf{H}
\left(\boldsymbol{A}\boldsymbol{w}_\mathrm{s}-\boldsymbol{b}_\mathrm{s}\right)
+
\lambda\boldsymbol{w}_\mathrm{s}
=
\boldsymbol{0}
\end{align}
which can be rearranged as
\begin{align}
\left(
\mu\boldsymbol{A}^\mathsf{H}\boldsymbol{A}
+
\lambda\boldsymbol{I}_{N_\mathrm{A}}
\right)
\boldsymbol{w}_\mathrm{s}
=
\mu\boldsymbol{A}^\mathsf{H}\boldsymbol{b}_\mathrm{s}.
\label{eq:app_normal_ws}
\end{align}
Hence,
\begin{align}
\boldsymbol{w}_\mathrm{s}(\lambda)
=
\left(
\mu\boldsymbol{A}^\mathsf{H}\boldsymbol{A}
+
\lambda\boldsymbol{I}_{N_\mathrm{A}}
\right)^{-1}
\mu\boldsymbol{A}^\mathsf{H}\boldsymbol{b}_\mathrm{s}
.
\label{eq:app_ws_solution}
\end{align}

Likewise, applying the stationarity condition with respect to
$\boldsymbol{W}_\mathrm{J}^{*}$ gives
\begin{align}
\frac{\partial\mathcal{L}}
{\partial\boldsymbol{W}_\mathrm{J}^{*}}
=&\,
\frac{1-\mu}{N_\mathrm{J}}
\boldsymbol{A}^\mathsf{H}
\left(
\boldsymbol{A}\boldsymbol{W}_\mathrm{J}-\boldsymbol{B}_\mathrm{J}
\right)
+
\lambda\boldsymbol{W}_\mathrm{J}
\nonumber\\
=&\,\boldsymbol{0}.
\end{align}
Therefore,
\begin{align}
\left(
\frac{1-\mu}{N_\mathrm{J}}\boldsymbol{A}^\mathsf{H}\boldsymbol{A}
+
\lambda\boldsymbol{I}_{N_\mathrm{A}}
\right)
\boldsymbol{W}_\mathrm{J}
=
\frac{1-\mu}{N_\mathrm{J}}
\boldsymbol{A}^\mathsf{H}\boldsymbol{B}_\mathrm{J}
\label{eq:app_normal_WJ}
\end{align}
and hence
\begin{align}
\boldsymbol{W}_\mathrm{J}(\lambda)
=
\left(
\frac{1-\mu}{N_\mathrm{J}}\boldsymbol{A}^\mathsf{H}\boldsymbol{A}
+
\lambda\boldsymbol{I}_{N_\mathrm{A}}
\right)^{-1}
\frac{1-\mu}{N_\mathrm{J}}
\boldsymbol{A}^\mathsf{H}\boldsymbol{B}_\mathrm{J}
.
\label{eq:app_WJ_solution}
\end{align}

Finally, the remaining KKT conditions associated with the power
constraint are

$\lambda \geq 0$, 
$\left\|\boldsymbol{w}_\mathrm{s}\right\|_2^2
+
\left\|\boldsymbol{W}_\mathrm{J}\right\|_\mathrm{F}^2
\leq 4RP_{\max}$,
$\lambda
\left(
\left\|\boldsymbol{w}_\mathrm{s}\right\|_2^2
+
\left\|\boldsymbol{W}_\mathrm{J}\right\|_\mathrm{F}^2
-
4RP_{\max}
\right)
=0$.
If the unconstrained solution obtained with $\lambda=0$ satisfies the power constraint, the constraint is inactive
and $\lambda=0$ is optimal. Otherwise, the power constraint is active,
so that $\lambda>0$ and
$\left\|\boldsymbol{w}_\mathrm{s}(\lambda)\right\|_2^2
+
\left\|\boldsymbol{W}_\mathrm{J}(\lambda)\right\|_\mathrm{F}^2
=
4RP_{\max}$.

Since the total transmit power is nonincreasing with respect to $\lambda$, the corresponding multiplier can be efficiently determined via a one-dimensional bisection search.

\bibliographystyle{IEEEtran}
\bibliography{ref}

\end{document}